\documentclass[11pt,a4paper]{article}
\usepackage[margin=2.7cm]{geometry}
\usepackage{amsthm,amsmath,amsfonts,amssymb}
\usepackage[authoryear,round]{natbib}
\usepackage{graphicx,microtype}
\usepackage[T1]{fontenc}
\usepackage[utf8]{inputenc}
\usepackage{lmodern}
\usepackage[colorlinks,citecolor=blue,urlcolor=blue,linkcolor=black]{hyperref}
\providecommand{\tightlist}{\setlength{\itemsep}{0pt}\setlength{\parskip}{0pt}}
\newenvironment{frontmatter}{}{\maketitle\begin{abstract}\noindent\papabstract\end{abstract}
  \noindent\textbf{Keywords:} \papkeywords.\par\smallskip\noindent\textbf{2020 Mathematics Subject Classification:} Primary
06A07; Secondary 05A15, 60C05, 62N01, 68Q17.\par\bigskip}
\newcommand{\runtitle}[1]{}
\newenvironment{acks}[1][Acknowledgements]{\section*{#1}}{}
\newenvironment{supplement}{\section*{Supplementary material}}{}
\newcommand{\stitle}[1]{\textbf{#1.} }
\newcommand{\sdescription}[1]{#1}
\usepackage{booktabs}
\theoremstyle{plain}
\newtheorem{theorem}{Theorem}[section]
\newtheorem{proposition}[theorem]{Proposition}
\newtheorem{lemma}[theorem]{Lemma}
\newtheorem{corollary}[theorem]{Corollary}
\theoremstyle{definition}

\numberwithin{equation}{section}

\newcommand{\papkeywords}{fiducial inference, interval
censoring, interval orders, linear extensions, permanent, random
interval orders}
\date{}
\author{M. Theodor Loots\\[2pt]\normalsize Department of Statistics,
University of Pretoria, Pretoria, South
Africa\\\normalsize\href{mailto:theodor.loots@up.ac.za}{\texttt{theodor.loots@up.ac.za}}}
\title{Linear extensions of interval orders: exact counting, a limit
theorem and complexity}

\begin{document}
\newcommand{\papabstract}{The number of orderings of interval-censored
observations consistent with the data is studied. An ordering is
consistent when it never places one observation after another whose
interval lies entirely to its right. The consistent orderings are the
linear extensions of an interval order. The uniform distribution on
these orderings underlies nonparametric fiducial inference and rank
tests, and its probabilities are ratios of these numbers. A generating
function for the number gives a reciprocity with permanents of
consecutive-ones matrices, and an algorithm whose state depends on the
censoring intervals open simultaneously, not on the exact observations.
Exact fiducial expectations for the survival function are computed for a
study of diabetic nephropathy, where two independent programs, one of
them supplied, agree on all counts for the larger group. For
independent, identically distributed intervals with finite endpoints,
the left or right one without atoms, the logarithm of the proportion of
consistent orderings is shown to be almost surely \(n\) times the
maximal expected nonparametric log-likelihood, up to \(o(n)\), if
finite. For uniform endpoints the \(n\)th root of this proportion tends
to one quarter, which answers a question on random interval orders. Both
limits were obtained independently by Nicolay (arXiv:2612.26078). Exact
computation is as hard as these permanents, and for semiorders at least
as hard as those of monotone matrices.}
\begin{frontmatter}
\runtitle{Linear extensions of interval orders}
\end{frontmatter}

\section{Introduction}\label{sec:intro}

Let \(X_1,\dots,X_n\) be unobserved real quantities, and suppose that
observation \(i\) is known only to satisfy \(L_i<X_i\le R_i\), i.e.~to
lie in the region \((L_i,R_i]\) (exact observations will be treated as
limits in Section \ref{sec:dist}). Exact, left-censored, right-censored
and interval-censored observations may be written in this form
\citep{Peto1973, Turnbull1976}. Nothing is said by the data about the
order of two quantities with overlapping regions, but \(X_i<X_j\) is
forced whenever \(R_i\le L_j\). An ordering of the \(n\) quantities is
called \emph{consistent} if it respects the forced relations, and the
number of consistent orderings is denoted by \(e(P)\).

\emph{What is known about the count.} The forced relations form an
interval order \citep{Fishburn1970}, the consistent orderings are its
linear extensions, and \(e(P)\) is the number of these. It was shown by
\citet{BrightwellWinkler1991} that counting linear extensions is
\#P-complete for general partial orders, and by \citet{DittmerPak2020}
that this remains true for orders of height two. Linear extensions were
counted in polynomial time by \citet{Atkinson1990} for orders with a
tree as covering graph. Almost uniform sampling and approximate counting
may be done in polynomial time for any partial order
\citep{KarzanovKhachiyan1991, BubleyDyer1999, Huber2006}. For interval
orders, the survey of \citet{ChanPak2025} records that the authors are
not aware of a study of the counting problem, nor of a conjecture on its
complexity.

Two results apply to interval orders. In the thesis of
\citet{Vandal1998} the linear extensions were partitioned into marked
configurations, which yields \(e(P)\) as a sum of products of
factorials. It was proved by \citet{EibenGanianKangasOrdyniak2019} that
counting linear extensions is fixed-parameter tractable in the treewidth
of the incomparability graph. For an interval order this graph is the
interval graph of the regions, and its treewidth is one less than the
largest number of regions sharing a point. Counting is therefore known
to be tractable if only a small number of regions overlap at any point.

For a random interval order, built from \(n\) independent intervals with
uniform endpoints \citep{JusticzScheinermanWinkler1990}, it was shown by
\citet{McDiarmidPenmanIliopoulos2018} that \(e(P)=n!\,2^{-\Theta(n)}\)
with high probability. They asked whether \((e(P)/n!)^{1/n}\) converges,
and noted that, by their bound, any limit would be at least \(2^{-6}\).

\emph{Use in statistics.} Several nonparametric procedures for censored
data rest on the uniform distribution on the consistent orderings. A
nonparametric fiducial approach to interval-censored data was proposed
by \citet{CuiHannigKosorok2024}, which extends the treatment of
right-censored data by \citet{CuiHannig2019} within generalised fiducial
inference \citep[see][]{HannigIyerLaiLee2016}. In this approach the
fiducial distribution of the distribution function is driven by a vector
\(U^\ast\), uniformly distributed on the set of \(u\in(0,1)^n\) for
which \(u_i<u_j\) whenever \(R_i\le L_j\). The order of the coordinates
of \(U^\ast\) is uniformly distributed on the consistent orderings, this
set has volume \(e(P)/n!\) \citep{Stanley1986}, and the lower and upper
fiducial bounds may be written as functions of \(U^\ast\).

Rank tests for censored data go back to \citet{Gehan1965}. Equal weight
was given by \citet{Prentice1978} to the rankings consistent with
right-censored data, and rank procedures for interval-censored data were
also built on the consistent rankings by \citet{SelfGrossman1986} and
\citet{Satten1996}. The equal weighting was called the underlying order
assumption by \citet{Vandal1998}, and consistent orderings were sampled
uniformly by \citet{MondalHinrichs2016} to obtain rank tests from
partially ordered data. In the works of Prentice, Self and Grossman,
Satten, Vandal, Mondal and Hinrichs, and Cui, Hannig and Kosorok, exact
probabilities under the equal weighting (for Satten's procedure, under
the null hypothesis) are ratios of counts \(e(P)\), for the data and for
the data subject to further restrictions.

For interval-censored data these probabilities are obtained by sampling
in the works cited. A Gibbs sampler was used by
\citet{CuiHannigKosorok2024}, and Gibbs sampling of rankings by
\citeauthor{Satten1996} \citetext{\citeyear{Satten1996}; \citealp[as
described by][]{MondalHinrichs2016}}. Marked configurations of known
probability were generated by \citet{Vandal1998}, while importance
sampling and Markov chains were used by \citet{MondalHinrichs2016}. For
right-censored data the fiducial distribution was sampled directly by
\citet{CuiHannig2019}, as a random reordering of uniform variables.

\emph{Results.} The results fall into four parts.

\begin{enumerate}
\def\labelenumi{\arabic{enumi}.}
\tightlist
\item
  \emph{Exact probabilities} (Sections \ref{sec:dist} to \ref{sec:alg}).
  It will be seen that the expectations of the fiducial bounds, and all
  probabilities under the uniform distribution on consistent orderings,
  are ratios of counts (\ref{eq:fid}). Closed forms, or a recursion in a
  single counter, are given for exact, left-censored and right-censored
  observations in any mixture, and for regions that are pairwise nested
  or disjoint (Proposition \ref{prop:solved}). For general data the
  count is shown to be the coefficient of \(z_1\cdots z_n\) in an
  explicit rational function, referred to here as the \emph{site
  formula} (Theorem \ref{thm:site}). Behind it lies a factorisation of
  the consistent orderings that follows the idea of the partition of
  Vandal, with cells taking the place of maximal antichains, and that
  refined Vandal's partition of the reflected order in all the tests
  reported. Both the generating function and its consequences are added
  here. Exact observations enter the formula only through integer
  exponents, and the resulting sum is evaluated by a recurrence that is
  carried out modulo primes (Propositions \ref{prop:gamma} and
  \ref{prop:unitpass}). Its state is governed by the censoring intervals
  open simultaneously, and is not enlarged by exact observations,
  whether tied or untied. This property, along with an explicit
  procedure and operation count, is what the recurrence adds to the
  tractability result cited above. With the recurrence the exact
  expectations of the fiducial bounds are obtained for a group of 277
  patients in a study of diabetic nephropathy (Table \ref{tab:fid}). For
  a second group, of 454 patients, the 224-digit count and the eight
  further counts behind Table \ref{tab:fid} are obtained from a supplied
  program alone, and agree with an earlier implementation for a graphics
  processor, which is not supplied.
\item
  \emph{Random intervals} (Section \ref{sec:random}). Let the intervals
  have finite endpoints and be drawn independently from a distribution
  under which the left or the right endpoint has no atoms. It will be
  shown that \(n^{-1}\log\{e(P)/n!\}\) then converges almost surely to
  the supremum, over distributions \(\mu\) of the event time, of the
  expected log-likelihood of a single interval-censored observation
  (Theorem \ref{thm:limit}). To exponential order the proportion of
  consistent orderings, i.e.~the volume of the support of \(U^\ast\), is
  thus governed by the population counterpart of the likelihood
  maximised by the estimator of \citet{Turnbull1976}. The lower bound by
  the maximised likelihood of the sample is the entropy bound of
  \citet{KahnKim1995}, written for interval orders. The expression of
  the entropy through families of intervals consistent with the order is
  due to
  \citet{CardinalFioriniJoretJungersMunro2010,CardinalFioriniJoretJungersMunro2013},
  and its interpretation as a maximised likelihood of interval-censored
  data is made here (Section \ref{sec:random}). For uniform endpoints
  the limit is \(\log\frac14\) (Corollary \ref{cor:quarter}), so that
  \((e(P)/n!)^{1/n}\to\frac14\), which answers the question of
  McDiarmid, Penman and Iliopoulos. The almost sure limit, as a
  variational problem over probability measures, and the value
  \(\frac14\) were also obtained by \citet{Nicolay2026} in a preprint of
  16 December 2026. The two proofs were found independently, and both
  cover the order polytope by boxes. In that preprint the intervals are
  closed and strictly ordered and may have any distribution, so that no
  condition on atoms is needed, and the exponential rates of all real
  moments are found as well. For uniform endpoints it also contains a
  large deviation principle and the asymptotic form of the mean. The
  convergence of the maximised log-likelihood of the sample to the same
  value, shown in Section \ref{sec:random}, is equivalent to the
  convergence of the graph entropy proved in that preprint. What is
  added here is the identification of both with nonparametric maximum
  likelihood, in the sample and in the population, and their reading for
  fiducial inference. Left- and right-censored observations have an
  infinite endpoint, and are not covered by the theorem.
\item
  \emph{Reciprocity and arithmetic} (Sections \ref{sec:site} and
  \ref{sec:arith}). From the site formula it follows that
  \(e(P)=(-1)^nS(-1)\) for a polynomial \(S\) with values at
  non-negative integers that count the injective maps of rows to columns
  allowed by a rectangular \(0/1\) matrix having consecutive ones in
  every row (Theorem \ref{thm:recip}). A reciprocity of this form holds
  for any partial order, by way of the characteristic polynomial of its
  cone in the braid arrangement
  \citep{Zaslavsky1977, DorpalenBarryKimReiner2021, ConnollyWhelan2024}.
  The polynomial \(S\) is not determined by the order and in general
  differs from the cone polynomial, and its use lies in the counting
  interpretation at non-negative integers. Each value is the permanent
  of a square matrix of this kind divided by a factorial, so that
  \(e(P)\) may be computed from \(n+1\) such permanents (Theorem
  \ref{thm:toperm}). Consecutive-ones permanents already occur in
  statistics, in the analysis of truncated data by
  \citet{DiaconisGrahamHolmes2001}. It is shown that the parity of
  \(e(P)\) is the determinant of a Gram matrix over the field of two
  elements (Theorem \ref{thm:parity}). Let \(c\) types forming a
  spanning tree, when read as edges joining the nodes \(0,\dots,c\),
  have multiplicities \(p-1-\kappa_s\), \(s=1,\dots,c\), for
  non-negative integers \(\kappa_s\) with sum \(|\kappa|\) and a prime
  \(p>c+|\kappa|\). Suppose further that other, pairwise distinct types,
  also distinct from the first \(c\), have multiplicities below \(p\).
  Then the count, divided by the factorials of the multiplicities, is
  congruent modulo \(p\) to a coefficient of a product of integer linear
  forms (Theorem \ref{thm:local}).
\item
  \emph{Complexity} (Section \ref{sec:complexity}). The permanent of a
  \(0/1\) matrix having consecutive ones in every row is obtained from
  \(d\) counts for interval orders, where \(d\) is the number of rows
  (Theorem \ref{thm:io}). From this and item 3 it follows that the two
  problems are polynomial-time equivalent. Likewise, the permanent of a
  monotone \(0/1\) matrix is obtained from \(d\) counts for semiorders,
  i.e.~the interval orders of regions of equal length (Theorem
  \ref{thm:semi}). Both reductions are unconditional. For these matrix
  classes the exact complexity of the permanent was described as open by
  \citet{DyerJerrumMuller2017}. A recent preprint of \citet{LiuMeng2026}
  states that it is \#P-complete for monotone matrices, and what follows
  from this is set out in Corollary \ref{cor:sharpP}. Exact
  probabilities under the equal weighting, such as the probability that
  a further observation is consistent with a given region, are therefore
  in general as hard to compute as these permanents. If the permanents
  are \#P-hard, these probabilities cannot be computed by a
  polynomial-time algorithm for all data unless the functions in \#P are
  computable in polynomial time, and sampling or approximate counting
  will then in general be necessary. Exact computation remains feasible
  as long as the overlap of the censoring intervals keeps the state of
  the recurrence small.
\end{enumerate}

The reciprocity in terms of consecutive-ones counts in Theorem
\ref{thm:recip}, the equivalence to the consecutive-ones permanent, the
parity theorem, and the two reductions do not appear in the works cited
here. These include the sections of Chan and Pak on interval orders,
semiorders and the complexity of counting, the Whitney numbers of poset
cones of Dorpalen-Barry, Kim and Reiner, the polynomial invariant of
partial orders of Connolly-Whelan and the entropy of partial orders of
Cardinal, Fiorini, Joret, Jungers and Munro. The limit in Theorem
\ref{thm:limit} and its value in Corollary \ref{cor:quarter} are shared
with \citet{Nicolay2026}, as stated above. Each proposition, theorem,
lemma and corollary, except Theorem \ref{thm:limit}, Corollary
\ref{cor:quarter} and the conditional Corollary \ref{cor:sharpP}, was
also tested numerically on small cases, either against direct
enumeration of linear extensions or, for statements of linear algebra,
against the definitions. For Theorem \ref{thm:semi} the instances small
enough to be run all have permanent \(0\) or \(1\). In support of the
limit statements, the union bound (\ref{eq:union}) and Lemma
\ref{lem:box} were checked against exact counts, and the value and the
optimality condition in Corollary \ref{cor:quarter} were checked by
numerical quadrature. Numbers of cases, the omitted proofs and the
programs are given in the supplement \citep{Supplement}.

\section{The distribution on consistent orderings}\label{sec:dist}

\subsection{Regions, types and counts}\label{regions-types-and-counts}

The data are \(n\) regions \((L_i,R_i]\), where
\(-\infty\le L_i<R_i\le\infty\). Write \(i\prec j\) if \(R_i\le L_j\).
An exact observation at \(v\) is taken to be the region
\((v-\varepsilon,v]\), for \(\varepsilon>0\) smaller than any positive
difference of endpoint values. It precedes region \(j\) exactly when
\(v\le L_j\) and follows it exactly when \(R_j<v\), and exact
observations tied at a value are unordered among themselves. The
relation \(\prec\) is a partial order \(P\), an interval order, and a
permutation of \(\{1,\dots,n\}\) in which \(i\) precedes \(j\) whenever
\(i\prec j\) is a consistent ordering, i.e.~a linear extension of \(P\).

Only the order of the endpoint values matters. Let \(t_0<t_1<\dots<t_c\)
be the distinct endpoint values and call \((t_{k-1},t_k]\) \emph{cell}
\(k\), \(k=1,\dots,c\), and \(t_j\) \emph{boundary} \(j\),
\(j=1,\dots,c-1\). A region \((t_l,t_h]\) is said to have \emph{type}
\((l,h)\), \(0\le l<h\le c\). It is the union of the cells
\(l+1,\dots,h\), and contains the boundaries \(l+1,\dots,h-1\) in its
interior. Then \begin{equation}
x\prec y\quad\Longleftrightarrow\quad h_x\le l_y. \label{eq:order}
\end{equation} From here on the data will be taken to be a finite family
of elements \(x\) of types \((l_x,h_x)\) on a grid \(0,\dots,c\), and
\(P\) is the order \eqref{eq:order}. Conversely, any such family is a
data set. Elements sharing a type will be referred to as \emph{twins}. A
type \((k-1,k)\) is called a \emph{unit} type, and an element of this
type lies in a single cell, as an exact observation does. A type
\((0,h)\) is called \emph{left-censored} and a type \((l,c)\)
\emph{right-censored}. Write \(K_k\) for the set of elements \(x\) for
which \(l_x<k\le h_x\) (i.e.~those with a region containing cell \(k\)),
and \(F_j=K_j\cap K_{j+1}\) for the set for which \(l_x<j<h_x\).

Two facts will be used repeatedly. If the family has \(m_e\) elements of
type \(e\), then \begin{equation}
e(P)=u(m)\prod_e m_e!, \label{eq:twins}
\end{equation} where \(u(m)\) is the number of words containing \(m_e\)
letters \(e\), in which the letters of type \(x\) precede those of type
\(y\) whenever \(h_x\le l_y\). Secondly, enlarging a region can only
remove relations in \eqref{eq:order}, so that \begin{equation}
e(P)\le e(P')\quad\text{whenever every region of $P$ is contained in the corresponding region of $P'$.} \label{eq:mono}
\end{equation}

\subsection{Fiducial probabilities as ratios of
counts}\label{fiducial-probabilities-as-ratios-of-counts}

Let \(U^\ast\) be uniformly distributed on
\(\{u\in(0,1)^n:u_i<u_j\text{ whenever }R_i\le L_j\}\). In the approach
of \citet{CuiHannigKosorok2024} the lower and upper fiducial bounds for
the distribution function at \(t\) are given by
\(F^L(t)=\max\{U_i^\ast:R_i\le t\}\) and
\(F^U(t)=\min\{U_i^\ast:L_i>t\}\), where \(\max\emptyset=0\) and
\(\min\emptyset=1\). Let \(LC(t)\) and \(RC(t)\) denote the numbers of
consistent orderings of the data and a further observation with region
\((-\infty,t]\), respectively \((t,\infty]\), and let \(U_0\) be uniform
on \((0,1)\) and independent of \(U^\ast\). The order of the coordinates
of \((U_0,U^\ast)\) is uniformly distributed on the \((n+1)\,e(P)\)
consistent orderings of the data augmented by an unrestricted further
observation. For \(t\) other than an endpoint value, \(U_0<F^U(t)\)
exactly when this ordering is consistent with the region \((-\infty,t]\)
for the further observation, and \(U_0>F^L(t)\) exactly when it is
consistent with \((t,\infty]\). It follows that \begin{equation}
\mathbb{E}\bigl[1-F^U(t)\bigr]=1-\frac{LC(t)}{(n+1)\,e(P)},\qquad \mathbb{E}\bigl[1-F^L(t)\bigr]=\frac{RC(t)}{(n+1)\,e(P)}. \label{eq:fid}
\end{equation} Thus the expectations of the lower and upper fiducial
bounds for the survival function are ratios of counts. Cui, Hannig and
Kosorok enter an exact observation as \(L=R=T\), and note that their
data-generating equation is modified in this case (their Appendix E).
The natural interpretation is that an exact observation at \(v\)
restricts \(u_i\) to \(F(v-)<u_i\le F(v)\), i.e.~to the event
\(F^{-1}(u_i)=v\). Relations induced in this way are those of Section
\ref{sec:dist}. An exact observation at \(v\) precedes a region \(j\) if
\(v\le L_j\), follows it if \(R_j<v\), and is unrelated to a region
ending at \(v\), since both values may then lie in \((F(v-),F(v)]\) in
either order.

Conversely, suppose that \(u\) satisfies these relations. Let \(F(t)\)
be the largest \(u_j\) over the observations \(j\) that end by \(t\) (a
region for which \(R_j\le t\), or an exact observation at \(v_j\le t\)),
and \(0\) if there is none, and let \(F\) jump to \(1\) at a finite
point beyond the finite endpoints, so that \(F\) is a distribution
function. Then \(u_i\le F(R_i)\) and \(u_i\le F(v_i)\), since \(i\)
itself is counted. Also \(F(L_i)<u_i\), since the observations \(j\)
counted in \(F(L_i)\) precede the region \(i\). Finally \(F(v_i-)<u_i\),
since the \(j\) counted in \(F(v_i-)\) have \(R_j<v_i\) or \(v_j<v_i\),
and hence precede the exact observation \(i\). Therefore the relations
of Section \ref{sec:dist} are exactly the conditions under which the
constraints are satisfied by some distribution function, and
(\ref{eq:fid}) holds for data containing exact observations. More
generally, under the uniform distribution on consistent orderings, the
probability that a set of further order relations holds is the count
with those relations imposed, divided by \(e(P)\).

\subsection{Data that are counted in closed
form}\label{data-that-are-counted-in-closed-form}

\begin{proposition}\label{prop:solved}
(a) \emph{Exact and right-censored observations.} Let the family consist of $q_k$ elements of unit type $(k-1,k)$, $k=1,\dots,c$, and of right-censored elements of types $(l_1,c),\dots,(l_s,c)$ with $l_1\ge\dots\ge l_s$. Then
\[
e(P)=\prod_{k=1}^{c}q_k!\ \prod_{i=1}^{s}\Bigl(i+\sum_{k>l_i}q_k\Bigr).
\]

(b) \emph{Exact, left-censored and right-censored observations.} Give a left-censored element $(0,h)$ the threshold $h$, a right-censored element $(l,c)$ the threshold $l$ and a unit element $(k-1,k)$ the threshold $k-\frac12$. A type that fits two of the three kinds, $(0,1)$, $(c-1,c)$ or $(0,c)$, may be treated as either, and $q_k$ is the number of elements treated as of unit type $(k-1,k)$. Insert the elements in decreasing order of threshold, right-censored before left-censored at equal thresholds. Put $f_0(0)=1$ and, when the $(i+1)$th element is inserted,
\begin{align*}
\text{left-censored:}\quad & f_{i+1}(b+1)=(b+1)\,f_i(b),\\
\text{unit:}\quad & f_{i+1}(b)=\textstyle\sum_{b'\ge b}f_i(b'),\\
\text{right-censored:}\quad & f_{i+1}(b)=\textstyle\sum_{b'\ge b}f_i(b')+(i-b)\,f_i(b),
\end{align*}
all other values being zero. Then $e(P)=\prod_kq_k!\,\sum_bf_n(b)$, in $O(n^2)$ additions and multiplications of integers.

(c) \emph{Nested or disjoint regions.} Let any two regions be nested (equal regions included) or disjoint. Number the elements so that a region is never properly contained in a later one, and let $d_i$ be the number of elements $i'>i$ with a region contained in region $i$. Then $e(P)=\prod_{i=1}^n(1+d_i)$.
\end{proposition}

All three parts are proved by inserting the elements one at a time and
counting the positions open to the new element. In (b) the number \(b\)
that is carried along is the number of elements preceding the first
right-censored or unit element. Current-status data, in which the
observations are left- or right-censored, are covered by (b). Proofs are
given in Section S1 of the supplement, which also establishes two linear
relations valid for all data, namely a cut relation, and an uncrossing
relation in which the count for two crossing regions is expressed in
terms of the counts for a nested and a disjoint pair.

\section{The site formula and reciprocity}\label{sec:site}

Attach variables \(z_x\) to the elements, and write
\(Z_A=\sum_{x\in A}z_x\) for a set \(A\) of elements. The \(c\) cells
and the \(c-1\) boundaries will be called \emph{sites}, taken in the
order cell \(1\), boundary \(1\), cell \(2\), \dots, cell \(c\). Element
\(x\) \emph{may use} the cells \(l_x+1,\dots,h_x\) and the boundaries
\(l_x+1,\dots,h_x-1\), which form a set of consecutive sites.

\begin{theorem}[site formula]\label{thm:site}
For any family of $n$ elements with types on the grid $0,\dots,c$,
\[
e(P)=[z_1\cdots z_n]\ \Phi(z),\qquad
\Phi(z)=\frac{\prod_{j=1}^{c-1}\bigl(1-Z_{F_j}\bigr)}{\prod_{k=1}^{c}\bigl(1-Z_{K_k}\bigr)},
\]
the coefficient of $z_1\cdots z_n$ in the power series $\Phi$. If the family has $m_e$ elements of type $e$, and $\Phi$ is written in one variable $z_e$ per type, then $u(m)=[z^m]\,\Phi(z)$ in \eqref{eq:twins}.
\end{theorem}

\begin{proof}
A linear extension is a word in which the elements occur exactly once and $x$ precedes $y$ whenever $h_x\le l_y$. Such words will be called valid. It will now be shown that the valid words are exactly the products $w_1w_2\cdots w_c$ in which $w_k$ is a word in the elements of $K_k$ that is either empty or begins with an element $x$ for which $l_x=k-1$, and that this factorisation is unique.

\emph{Such a product is valid.} If $y$ in $w_{k'}$ precedes $x$ in $w_k$, then $k'\le k$ and $l_y<k'\le k\le h_x$, and hence $h_x\le l_y$ fails.

\emph{A valid word factorises.} Read the word from the left using a pointer $k$, initially $0$, maintaining that the elements read so far have $l<k$ and, if $k\ge1$, that an element $y$ for which $l_y=k-1$ has been read. Let $x$ be the next element. If $k\ge1$ then $h_x\ge k$, for otherwise $h_x\le k-1=l_y$ while $y$ precedes $x$. If $l_x<k$, then $x\in K_k$, and $x$ is appended to $w_k$. If $l_x\ge k$, the pointer is moved to $l_x+1$, and $x$ opens $w_{l_x+1}$. Blocks that are never opened are left empty.

\emph{Uniqueness.} In any such product the elements of $w_1\cdots w_k$ have $l<k$, and a non-empty $w_k$ begins with an element for which $l=k-1$. Hence the first elements of the non-empty blocks are exactly the elements with $l$ larger than that of any earlier element, and the index of a block is determined by its first element.

\emph{Generating function.} The words in the elements of $K_k$, repetition being allowed, have generating function $1/(1-Z_{K_k})$, and those that begin with an element of $K_k$ for which $l\ne k-1$, i.e. with an element of $F_{k-1}=K_{k-1}\cap K_k$, have $Z_{F_{k-1}}/(1-Z_{K_k})$. The admissible blocks $w_k$ therefore have generating function $(1-Z_{F_{k-1}})/(1-Z_{K_k})$, where $Z_{F_0}=0$, and the products $w_1\cdots w_c$ have $\Phi$. Valid words are the products in which the elements occur exactly once. The same argument, applied to words in letters that are types ($m_e$ letters of type $e$), gives $u(m)=[z^m]\Phi$.
\end{proof}

This factorisation into blocks follows the idea of the partition of the
linear extensions into marked configurations given by
\citet[Definitions 3.3 to 3.6, Lemma 3.3 and Theorem 3.4]{Vandal1998}.
In this partition an element is assigned to a maximal antichain
containing it, and an occupied antichain carries a marker, i.e.~an
element occurring in it for the last time, which is placed after the
others. After reflection of the line, cells take the place of maximal
antichains in the factorisation, and the first element of a block takes
the place of the marker. When grouped by the blocks of the elements and
the first elements of the blocks, the factorisation of \(P\) refined
Vandal's partition of the reflected order in all of 1500 random
families, and coincided with it in 1145. For the regions \((1,2]\),
\((0,3]\) and \((1,3]\), for which \(e(P)=6\), it has four classes
against Vandal's three. Although the refinement was observed in these
tests, it is not proved here, and the other pairings are reported in
Section S6 of the supplement. The generating function, in which the
condition on the first element becomes the factor \(1-Z_{F_{k-1}}\) of
the numerator, is added here, as is what follows from it.

\begin{corollary}[expansion over sites]\label{cor:expansion}
Call a map $\varphi$ that sends every element to a site it may use, at most one element to each boundary, an assignment. Let $\beta(\varphi)$ be the number of elements sent to boundaries and $\lambda_k(\varphi)$ the number sent to cell $k$. Then
\[
e(P)=\sum_{\varphi}(-1)^{\beta(\varphi)}\prod_{k=1}^{c}\lambda_k(\varphi)!\,.
\]
\end{corollary}

\begin{proof}
Expand $1/(1-Z_{K_k})=\sum_{\lambda\ge0}Z_{K_k}^{\lambda}$. A monomial of $\Phi$ is obtained by choosing from each factor $1-Z_{F_j}$ either $1$ or $-z_x$, where $x\in F_j$, and from each $Z_{K_k}^{\lambda_k}$ a sequence of $\lambda_k$ elements of $K_k$. The monomial is $z_1\cdots z_n$ exactly when the elements are chosen once, and the choices then amount to an assignment along with an ordering of the elements within the cells.
\end{proof}

\begin{theorem}[reciprocity]\label{thm:recip}
Let every cell consist of $N$ distinct sites, for an integer $N\ge0$, and every boundary of one site, and allow an element the sites of the cells and boundaries it may use. Let $S(N)$ be the number of ways to give every element a site of its own. Then:

(a) $S(N)$ is the number of injective maps from rows to columns that respect a $0/1$ matrix with $n$ rows, $cN+c-1$ columns and consecutive ones in every row.

(b) $S$ is a polynomial in $N$ of degree at most $n$ with integer coefficients.

(c) $e(P)=(-1)^n\,S(-1)$.

(d) $e(P)=\sum_{N=0}^{n}(-1)^{n-N}\binom{n+1}{N+1}\,S(N)$.
\end{theorem}

\begin{proof}
(a) List the sites in the order cell $1$ ($N$ columns), boundary $1$, cell $2$ ($N$ columns), and so on. The row of element $x$ has ones in the columns of the sites it may use, which are consecutive. (b) and (c). Grouping the injective maps by the assignment $\varphi$ they induce on cells and boundaries gives
\[
S(N)=\sum_{\varphi}\ \prod_{k=1}^{c}N(N-1)\cdots\bigl(N-\lambda_k(\varphi)+1\bigr),
\]
a sum of integer polynomials of degree $\sum_k\lambda_k=n-\beta(\varphi)\le n$. At $N=-1$ the product is $(-1)^{n-\beta(\varphi)}\prod_k\lambda_k(\varphi)!$, and Corollary \ref{cor:expansion} gives $(-1)^nS(-1)=e(P)$. (d) The $(n+1)$th difference of a polynomial of degree at most $n$ vanishes, i.e. $\sum_{i=0}^{n+1}(-1)^{n+1-i}\binom{n+1}{i}S(i-1)=0$. Solving for $S(-1)$ and using (c) gives the result.
\end{proof}

At \(N=-1\) a cell behaves as a place that may hold any number of
elements in any order, and a boundary as a place for no more than a
single element, counted with a sign. The evaluation of a counting
polynomial at \(-1\) has the form of the theorem of \citet{Stanley1973}
on the chromatic polynomial. For linear extensions a reciprocity of this
kind exists for any partial order. The linear extensions of \(P\)
correspond to the chambers of the braid arrangement inside the cone of
\(P\), and by the theorem of \citet{Zaslavsky1977}, \(e(P)\) is
therefore \((-1)^n\) times the value at \(-1\) of the characteristic
polynomial of this cone. Its coefficients are the Whitney numbers
studied by \citet{DorpalenBarryKimReiner2021}. For orders without an
induced \(2+2\), i.e.~the interval orders, it was shown by \citet[Lemma
85]{ConnollyWhelan2024} that the polynomial invariant of the
linear-extension character on the Hopf monoid of partial orders is the
Poincaré polynomial of the cone with its coefficients reversed. It
therefore agrees with the characteristic polynomial up to the signs of
its coefficients. He also gave a formula involving cancellations for the
value of his invariant at \(-1\), which is not \(e(P)\) (Theorem 76).
The polynomial \(S\) of Theorem \ref{thm:recip} is not determined by
\(P\), since it depends on the types, and in general it differs from the
cone polynomial. For \(n\) unit elements in a single cell it is equal to
\(N(N-1)\cdots(N-n+1)\), the characteristic polynomial of the cone of an
antichain. Different polynomials may, however, arise from the same
order. An antichain of two elements gives \(S(N)=N(N-1)\) if both are
unit elements of the same cell, but \(S(N)=2N^2\) if their types are
\((0,1)\) and \((0,2)\). At non-negative integers the values of \(S\)
count injective maps under consecutive-ones constraints, which is what
will be used in Theorem \ref{thm:toperm}. When all \(2n\) endpoints are
distinct, the greater part of the sites cancel. Cell \(k\) is called an
LR cell if \(t_{k-1}\) is a left endpoint and \(t_k\) a right endpoint,
and an RL cell in the opposite case. It is shown in Section S2 of the
supplement that \begin{equation}
e(P)=[z_1\cdots z_n]\ \prod_{k\ \mathrm{RL}}\bigl(1-Z_{K_k}\bigr)\Big/\prod_{k\ \mathrm{LR}}\bigl(1-Z_{K_k}\bigr), \label{eq:gaptype}
\end{equation} and that Theorem \ref{thm:recip} holds if the LR cells
are given \(N\) sites and the RL cells a single site. For example, the
regions \((1,4]\), \((2,6]\), \((3,5]\) overlap pairwise, so that
\(e(P)=6\). Here the only LR cell is \((3,4]\), there is no RL cell,
\(S(N)=N(N-1)(N-2)\) and \((-1)^3S(-1)=6\).

\begin{theorem}[counts from permanents]\label{thm:toperm}
The number of consistent orderings of $n$ regions is an integer combination of the permanents of at most $n+1$ square $0/1$ matrices, each divided by a factorial, with the binomial coefficients of Theorem \ref{thm:recip}(d). These matrices have consecutive ones in every row and at most $2n^2+n-2$ rows. In particular a polynomial-time algorithm for such permanents gives one for $e(P)$.
\end{theorem}

\begin{proof}
On the grid of its endpoint values the family has $c\le2n-1$ cells. For $N=0,\dots,n$ the matrix of Theorem \ref{thm:recip}(a) has $n$ rows and $M=cN+c-1\le2n^2+n-2$ columns. If $M<n$ then $S(N)=0$. Otherwise append $M-n$ rows of ones. The matrix is then square, having consecutive ones in every row, and an injective map of the first $n$ rows may be extended in $(M-n)!$ ways, so that its permanent is $(M-n)!\,S(N)$. Theorem \ref{thm:recip}(d) completes the proof.
\end{proof}

\section{Exact computation}\label{sec:alg}

\subsection{The Gamma-gap form and the
recurrence}\label{the-gamma-gap-form-and-the-recurrence}

Elements of unit type may be removed from the site formula. An element
of unit type is called \emph{private}, and any other element
\emph{shared}. Let \(q_k\) be the number of private elements of cell
\(k\), and let the \emph{shared set} of a site be the set of shared
elements that may use it. Consecutive sites with an identical non-empty
shared set are merged into a \emph{gap}, the gaps being numbered
\(1,\dots,G\) along the line. In terms of the data, a gap is a stretch
of the time axis on which the set of censoring intervals present stays
unchanged. The \emph{shape} of gap \(g\) is defined as the integer \[
\epsilon_g=\sum_{\text{cells $k$ in $g$}}(q_k+1)\ -\ \#\{\text{boundaries in $g$}\}\ \ge-1.
\] Gaps with a shared set containing a given shared element \(x\) are
consecutive, say \(\gamma_x,\dots,\gamma'_x\). Write
\(a^{(\lambda)}=a(a+1)\cdots(a+\lambda-1)\) for the rising factorial,
\(a^{(0)}=1\).

\begin{proposition}[Gamma-gap form]\label{prop:gamma}
With the sum over all maps $\varphi$ that send every shared element $x$ to one of the gaps $\gamma_x,\dots,\gamma'_x$, and $\lambda_g(\varphi)$ the number of elements sent to gap $g$,
\[
e(P)=\prod_{k=1}^{c}q_k!\ \cdot W,\qquad W=\sum_{\varphi}\ \prod_{g=1}^{G}\epsilon_g^{(\lambda_g(\varphi))}.
\]
\end{proposition}

\begin{proof}
The variable of a private element of cell $k$ occurs in $\Phi$ only in $Z_{K_k}$. If $Z'$ denotes the sum over the shared elements of $K_k$, the coefficient of the product of the $q_k$ private variables in $(1-Z'-z_1-\dots-z_{q_k})^{-1}$ is $q_k!\,(1-Z')^{-(q_k+1)}$. Hence $e(P)=\prod_kq_k!$ times the coefficient of the product of the shared variables in a product of factors $(1-Z_A)^{-\epsilon_g}$, one for each gap $g$ with shared set $A$. For any integer $\epsilon$, $(1-Z)^{-\epsilon}=\sum_{\lambda\ge0}\epsilon^{(\lambda)}Z^{\lambda}/\lambda!$, and the coefficient of a product of $\lambda$ distinct variables in $Z_A^{\lambda}$ is $\lambda!$ if they belong to $A$, and $0$ otherwise.
\end{proof}

Exact observations therefore change only the shapes. If the shapes are
positive, \(\epsilon^{(\lambda)}\) is the \(\lambda\)th moment of a
Gamma variable of shape \(\epsilon\), and \(W\) is the expectation of
\(\prod_xY_x\), where \(Y_x\) is the sum, over the gaps of \(x\), of
independent Gamma variables of shapes \(\epsilon_g\), which explains the
name. A gap of shape \(-1\) holds either no element or a single element,
which is given weight \(-1\), and a gap of shape \(0\) holds none.

With a sweep over the gaps the sum \(W\) can now be evaluated. Shared
elements with a common last gap are said to form a \emph{class}, which
is open from the first gap of its first element to its last gap. The
started and unassigned elements of a class are interchangeable for the
rest of the sweep. The state is the vector \(u=(u_a)\) of numbers of
started, unassigned elements, indexed by the open classes, and an array
\(T[u]\) holds the total weight of the partial assignments in this
state, where initially \(T=1\).

\begin{proposition}[unit-pass recurrence]\label{prop:unitpass}
(a) Processing gap $g$ consists of three steps. (i) The elements that start at $g$ enter unassigned: $T[u]$ moves to $T[u+s]$, $s_a$ being the number of these in class $a$. (ii) $T$ is replaced by $(1-D)^{-\epsilon_g}T$, where $(DT)[u]=\sum_a(u_a+1)\,T[u+1_a]$ and $1_a$ is the unit vector of class $a$. For $\epsilon_g>0$ this is $\epsilon_g$ passes of the in-place update $T[u]\leftarrow T[u]+\sum_a(u_a+1)\,T[u+1_a]$ taken in decreasing order of $u$, and for $\epsilon_g=-1$ one pass of $T[u]\leftarrow T[u]-\sum_a(u_a+1)T[u+1_a]$ in increasing order. (iii) For the class with last gap $g$ only the entries with $u_a=0$ are kept, and the coordinate is dropped. After the last gap, $T=W$.

(b) The class of the elements with last gap $G$ need not be stored. If $k$ of these elements start at gap $g$, then after step (i) every entry $T[u]$ is multiplied by $(\mathrm E_g+|u|+\rho_g)^{(k)}$, where $\mathrm E_g=\epsilon_g+\dots+\epsilon_G$, $|u|=\sum_au_a$ and $\rho_g$ is the number of shared elements that start after gap $g$. The $k$ elements are then discarded.
\end{proposition}

Section S3 of the supplement contains the proof. Part (b) rests on the
identity \(\mathcal L(S^kf)=(\mathrm E+\delta)^{(k)}\mathcal L(f)\),
where \(\mathcal L\) is the functional for which
\(\mathcal L\bigl(\prod_gy_g^{\lambda_g}\bigr)=\prod_g\epsilon_g^{(\lambda_g)}\),
\(f\) is a homogeneous polynomial of degree \(\delta\) in the variables
of a set of gaps, \(S\) is their sum and \(\mathrm E\) is the sum of
their shapes. For positive shapes it is the independence of the sum and
the proportions of independent Gamma variables.

\emph{Cost.} Suppose that \(M_a(g)\) elements of class \(a\) have
started by gap \(g\), and that \(\omega_g\) classes are open. The sweep
of part (a) then requires at most
\(\sum_g|\epsilon_g|\,\omega_g\prod_a(M_a(g)+1)\) multiplications by
integers not exceeding \(n\), and as many additions, the product being
over the classes open at \(g\), and \(\sum_g|\epsilon_g|\le n+2c\). This
cost is therefore polynomial in \(n\) if the number of open classes is
bounded, and exponential only in this number. It was shown by
\citet{EibenGanianKangasOrdyniak2019} that the count is tractable if
only a small number of regions overlap. Their parameter is the largest
number of regions that share a point, less one, and exact observations
count towards it. In the present recurrence exact observations change
the shapes but not the state, and regions with a common last gap share a
coordinate. No comparison of running times is made. Either direction may
be chosen for the sweep, since reflecting the line leaves \(e(P)\)
unchanged.

\emph{Exact integers.} Since the sweep uses only additions and
multiplications, it may be run modulo a prime. By \eqref{eq:mono},
replacing the shared regions that are not one-sided by \((0,h)\), or
these regions by \((l,c)\), gives a family with the same numbers \(q_k\)
of elements of unit type, for which the count is at least \(e(P)\) and
is given by Proposition \ref{prop:solved}(b). Division of this count by
\(\prod_kq_k!\) gives a bound for \(W\). Residues modulo distinct primes
with a product exceeding the bound then determine \(W\) by the Chinese
remainder theorem.

\subsection{Two groups of a study of diabetic
nephropathy}\label{sec:data}

This application uses the data set IR\_diabetes of the R package icenReg
\citep{AndersonBergman2017}, which gives times from the onset of type 1
diabetes to diabetic nephropathy for 731 patients, for which the package
documentation gives \citet{BorchJohnsen1985} as the reference. Intervals
are read as \((L,R]\), and since exact times coincide with interval
endpoints in these data, the counts depend on this reading. There are
277 women, of whom 237 have exact times and 40 have times known up to an
interval \((L,R]\), and 454 men, of whom 358 have exact times and 96
intervals. In both groups the exact times take 35 distinct values. Tied
exact observations are twins, and the counts will be reported as
\(C=e(P)/\prod_vm_v!\), where \(m_v\) is the number of exact
observations at \(v\). This count is the number of consistent orderings
if tied exact observations are kept in a fixed order, and here it is
equal to \(W\).

For the women the reflected sweep has 36 gaps with shapes between \(-1\)
and \(24\), 15 classes and no more than \(1\,451\,520\) states. The
bound is \(2^{295.2}\), eleven primes below \(2^{31}\) were used and a
twelfth as a check, at about a second for a prime, and \begin{align*}
C_{\mathrm{women}}={}&3702949148917448476345160807359171893833116\\
&83470377037126541680228350475885729971765248,
\end{align*} an integer of 87 digits, while \(e(P)\) has 247 digits.

For the men the sweep of Proposition \ref{prop:unitpass}(a) would
require \(8.0\times10^{10}\) states, and two programs were used. The
first, an implementation of the same sum for a graphics processor that
is not supplied with the paper, produced the residues of all nine counts
modulo 27 primes below \(2^{31}\). For the women it reproduced the count
above digit for digit.

The second program was written independently from the text of the paper
(Sections 2.1 and 4, and Propositions \ref{prop:gamma} and
\ref{prop:unitpass}(a)), without access to the code of the first, and is
supplied. It deletes the gaps of shape \(0\), which, by Proposition
\ref{prop:gamma}, take no element. Next, the last class is removed by
the identity that was introduced for this purpose and is proved here as
Proposition \ref{prop:unitpass}(b). This leaves \(5.6\times10^{8}\)
states, and takes between 11 and 29 minutes of processor time for a
residue on a single core. By the second program the count, and the eight
further counts behind Table \ref{tab:fid}, were computed modulo all 27
primes, and the Chinese remainder theorem, applied to these residues
alone, gives all nine integers. For the count the bound is
\(2^{777.3}\), which is below the product of any 26 of the primes, and
the reconstruction is unchanged if any single prime is dropped. This
count has 224 digits, \[
C_{\mathrm{men}}=47864220404629896010\ldots85373285300869004305367040000000,
\] where \(\log_{10}C_{\mathrm{men}}=223.680011\) to six decimals. All
eight further counts are below \(2^{786.1}\), the largest of the bounds
obtained, as for \(C\), by applying Proposition \ref{prop:solved}(b) to
each augmented family. This bound is less than the product of any 26 of
the primes, and each reconstruction is unchanged if any single prime is
dropped. All 243 residues of the second program equal those of the first
implementation, which therefore gives the same nine integers.

Table \ref{tab:fid} gives the exact expectations \eqref{eq:fid}, in
which the factor \(\prod_vm_v!\) cancels. These rational numbers have
numerators of 81 to 83 digits for the women and 194 to 198 digits for
the men, and are listed in the files \texttt{out\_women.txt} and
\texttt{out\_men\_stored.txt} of the folder \texttt{checks} that
accompanies the supplement. Both supplied programs are described in the
supplement, which also outlines the first implementation.

\begin{table}[ht]
\centering
\caption{Exact expectations \eqref{eq:fid} of the lower and upper fiducial bounds for the probability of no nephropathy by time $t$, rounded to 12 decimals. The columns for the women are computed from the recurrence with 11 primes and a check prime, and agree with the supplied second program. The columns for the men are reconstructed from the residues, at 27 primes, of the supplied second program, and agree with the first implementation, which is not supplied.}\label{tab:fid}
\begin{tabular}{lcccc}
\toprule
 & \multicolumn{2}{c}{Women, $n=277$} & \multicolumn{2}{c}{Men, $n=454$}\\
$t$ & lower & upper & lower & upper\\
\midrule
12.5 & 0.720173858628 & 0.724583316789 & 0.820542070760 & 0.823553563510\\
17.5 & 0.352044442750 & 0.356150021173 & 0.431592518805 & 0.434367409886\\
22.5 & 0.132710805050 & 0.136623635640 & 0.164975120741 & 0.167492216934\\
27.5 & 0.048239727264 & 0.052002536529 & 0.051598386255 & 0.053922608574\\
\bottomrule
\end{tabular}
\end{table}

\section{Random intervals}\label{sec:random}

This section considers how many of the \(n!\) orderings will be
consistent if the censoring intervals are themselves random. Let
\((L_i,R_i)\), \(i\ge1\), be independent with a common distribution
\(\nu\) on \(\{0<L<R<1\}\), let \(P_n\) be the interval order of the
first \(n\) regions and \(e_n=e(P_n)\). The proportion \(e_n/n!\) is the
probability that independent uniform variables \(U_1,\dots,U_n\) satisfy
\(U_i<U_j\) whenever \(R_i\le L_j\), i.e.~the volume of the support of
the vector \(U^\ast\) in Section \ref{sec:dist}. For a subprobability
measure \(\mu\) on \([0,1]\), i.e.~a measure of total mass at most one,
put \[
\Lambda_\nu(\mu)=\mathbb{E}_\nu\log\mu\bigl([L,R]\bigr)\in[-\infty,0],\qquad J(\nu)=\sup_\mu\Lambda_\nu(\mu).
\] If the event time has distribution \(\mu\) and is only known to lie
in the region with endpoints \(L\) and \(R\), then \(\log\mu([L,R])\) is
its contribution to the nonparametric log-likelihood maximised by the
estimator of \citeauthor{Turnbull1976}
\citetext{\citeyear{Turnbull1976}; \citealp[see
also][]{GentlemanGeyer1994}}. Thus \(\Lambda_\nu(\mu)\) is the expected
log-likelihood of a single observation, and \(J(\nu)\) is the largest
such value. Since adding mass to \(\mu\) can only increase
\(\mu([L,R])\), the supremum is unchanged when taken over probability
measures.

\begin{theorem}\label{thm:limit}
Almost surely, $\limsup_{n}n^{-1}\log(e_n/n!)\le J(\nu)$. If the distribution of $L$ or that of $R$ has no atoms, then almost surely
\[
\lim_{n\to\infty}\frac1n\log\frac{e_n}{n!}=J(\nu).
\]
\end{theorem}

For finite endpoints no generality is lost by the restriction to
\((0,1)\). Suppose that \((L,R)\) has any distribution \(\nu'\) on
\(\{-\infty<L<R<\infty\}\), and let \(\varphi\) be a strictly increasing
continuous map of the real line onto \((0,1)\). Then \(R_i\le L_j\)
exactly when \(\varphi(R_i)\le\varphi(L_j)\), so that the regions
\((\varphi(L_i),\varphi(R_i)]\) are ordered identically and give the
same \(e_n\). Their distribution \(\nu\), i.e.~the image of \(\nu'\),
lies on \(\{0<L<R<1\}\), and its endpoints have atoms exactly when those
of \(\nu'\) do. Moreover \(\mu\mapsto\mu\circ\varphi^{-1}\) maps the
subprobability measures on the real line onto those on \((0,1)\), and
\(\mu\circ\varphi^{-1}([\varphi(L),\varphi(R)])=\mu([L,R])\). Mass at
\(0\) or \(1\) leaves \(\mu([L,R])\) unchanged for \(0<L<R<1\). Hence
\(J(\nu)=\sup_\mu\mathbb{E}_{\nu'}\log\mu([L,R])\), the supremum over
subprobability measures on the real line, and Theorem \ref{thm:limit}
holds for \(\nu'\) with this value.

Some condition on atoms is needed for the equality. If \(\nu\) puts mass
\(\frac12\) on each of the regions \((0.2,0.5]\) and \((0.5,0.8]\),
these are ordered, and \(e_n=k!\,(n-k)!\), where \(k\) is the number of
the first kind. Then \(n^{-1}\log(e_n/n!)\to-\log2\), while
\(J(\nu)=0\), which is attained by the unit mass at \(0.5\). In what
follows the lower bound of the theorem will be obtained from a box
inside the support of \(U^\ast\), and the upper bound by covering the
support by finitely many boxes.

\begin{lemma}\label{lem:box}
For regions $(L_i,R_i]$, $i=1,\dots,n$, and every non-decreasing $a:[-\infty,\infty]\to[0,1]$,
\[
\frac{e(P)}{n!}\ \ge\ \prod_{i=1}^n\bigl(a(R_i)-a(L_i)\bigr).
\]
In particular $e(P)/n!\ge e^{nJ_n}$, where $e^{nJ_n}$ is the maximum of the nonparametric likelihood $\prod_i\{F(R_i)-F(L_i)\}$ over non-decreasing $F:[-\infty,\infty]\to[0,1]$ (infinite endpoints being allowed, Section \ref{sec:dist}). The maximum is attained by a distribution function, extended by $F(-\infty)=0$ and $F(\infty)=1$, and $J_n$ is the maximised nonparametric log-likelihood per observation.
\end{lemma}

Written for interval orders, the second statement is the lower bound
\(e(P)\ge n!\,2^{-nH(G)}\) of \citet{KahnKim1995}, where \(H(G)\) is the
entropy of the comparability graph \citetext{\citealp[equation
(1)]{McDiarmidPenmanIliopoulos2018}; \citealp[Theorem
3.16]{ChanPak2025}}. This entropy was expressed by \citet[Lemma
4]{CardinalFioriniJoretJungersMunro2013}, following
\citet{CardinalFioriniJoretJungersMunro2010}, for any partial order, as
a minimum of \(-n^{-1}\sum_v\log_2x_v\) over families of intervals in
\((0,1)\) consistent with the order, \(x_v\) being their lengths. The
antichains of an interval order are the sets of regions that share a
point, and the chain polytope over which \(H(G)\) is defined therefore
consists of the vectors dominated coordinatewise by a vector
\(\bigl(\mu((L_i,R_i])\bigr)_i\) for a subprobability measure \(\mu\).
Since \(\sum_i\log x_i\) is largest on such vectors, \(2^{-nH(G)}\) is
the maximised likelihood of the regions, read as interval-censored data.
For closed intervals under strict order the identity of \(2^{-nH(G)}\)
with the largest value of \(\prod_i\mu([L_i,R_i])\) is equation (7) of
\citet{Nicolay2026}, where the entropy is taken with natural logarithms.
Its reading as a maximised likelihood of interval-censored data is made
here. In the proof below the box argument of Kahn and Kim is used in its
order-polytope form, as given by \citet[Section
3]{CardinalFioriniJoretJungersMunro2013}.

\begin{proof}
If $a(L_i)<u_i<a(R_i)$ for all $i$ and $R_i\le L_j$, then $u_i<a(R_i)\le a(L_j)<u_j$. It follows that the box $\prod_i(a(L_i),a(R_i))$ lies in the set of volume $e(P)/n!$.
\end{proof}

\begin{proof}[Proof of Theorem \ref{thm:limit}]
\emph{Lower bound.} Let $\mu$ be such that $\Lambda_\nu(\mu)>-\infty$. If $L$ has no atoms, put $a(x)=\mu([0,x])$. Then $a(R)-a(L)=\mu((L,R])$, which is equal to $\mu([L,R])$ almost surely, since $\mu$ has countably many atoms. If $R$ has no atoms, put $a(x)=\mu([0,x))$, so that $a(R)-a(L)=\mu([L,R))=\mu([L,R])$ almost surely. By Lemma \ref{lem:box} and the strong law of large numbers, applied to the variables $\log\mu([L_i,R_i])\le0$ of finite mean, $\liminf_nn^{-1}\log(e_n/n!)\ge\Lambda_\nu(\mu)$ almost surely. The lower bound is obtained by taking a sequence $\mu_k$ for which $\Lambda_\nu(\mu_k)\to J(\nu)$, and it is empty if $J(\nu)=-\infty$.

\emph{Upper bound for a fixed sample.} Fix integers $m,M\ge1$, the grid points $s_r=r/m$, $r=0,\dots,m$, and $\delta=1/M$. For $u\in(0,1)^n$ let $A_r=\max\{u_j:R_j<s_r\}$, where $\max\emptyset=0$, so that $A_r$ is non-decreasing in $r$. Given an observation $i$, let $r'(i)$ be the largest $r$ for which $s_r<L_i$, and $r(i)$ the smallest $r$ for which $s_r>R_i$. If $u$ satisfies $u_j<u_i$ whenever $R_j\le L_i$, then
\[
A_{r'(i)}\le u_i\le A_{r(i)}\qquad(i=1,\dots,n):
\]
the right inequality since $R_i<s_{r(i)}$, and the left since the $j$ for which $R_j<s_{r'(i)}$ have $R_j<L_i$. Put $\alpha_r=\delta\lfloor A_r/\delta\rfloor$. Then $u_i\in[\alpha_{r'(i)},\alpha_{r(i)}+\delta]$, and $\alpha=(\alpha_0,\dots,\alpha_m)$ is among the $\binom{m+M+1}{m+1}$ non-decreasing sequences taking values in $\{0,\delta,\dots,1\}$. A union bound over these sequences gives, for any sample,
\begin{equation}
\frac{e_n}{n!}\le\binom{m+M+1}{m+1}\max_\alpha\prod_{i=1}^n\min\bigl(1,\ \alpha_{r(i)}-\alpha_{r'(i)}+\delta\bigr). \label{eq:union}
\end{equation}

\emph{Limit in $n$.} The number of sequences does not depend on $n$, and each factor lies in $[\delta,1]$. By the strong law of large numbers, for any fixed $\alpha$, and hence for the maximum over the finitely many $\alpha$, almost surely
\[
\limsup_{n}\frac1n\log\frac{e_n}{n!}\le V_{m,M}:=\max_\alpha\mathbb{E}_\nu\log\min\bigl(1,\ \alpha_{r(L,R)}-\alpha_{r'(L,R)}+\delta\bigr),
\]
where $r'(L,R)$ and $r(L,R)$ are defined as $r'(i)$ and $r(i)$. This holds almost surely for all $m$ and $M$ simultaneously.

\emph{Limit in the grid.} Let $m_k\to\infty$ and $\delta_k\to0$, let $\alpha^{(k)}$ attain $V_k=V_{m_k,M_k}$, and regard it as the step function $a_k(x)=\alpha^{(k)}_{\lfloor m_kx\rfloor}$ on $[0,1]$. Pass to a subsequence along which $V_k$ converges to $\liminf_kV_k$, and then, by Helly's selection theorem, to a further subsequence along which $a_k$ converges pointwise to a non-decreasing $a_\infty:[0,1]\to[0,1]$. Fix $0<L<R<1$. For $R<R'\le1$, eventually $s_{r(L,R)}\le R+1/m_k<R'$, so that $\alpha^{(k)}_{r(L,R)}\le a_k(R')\to a_\infty(R')$. Similarly, $\alpha^{(k)}_{r'(L,R)}\ge a_k(L')\to a_\infty(L')$ for $0\le L'<L$. Hence the upper limit of the integrand is bounded above by $\log\{a_\infty(R+)-a_\infty(L-)\}=\log\mu_\infty([L,R])$, where $\mu_\infty$ is the measure on $(0,1)$ for which $\mu_\infty([x,y])=a_\infty(y+)-a_\infty(x-)$, a subprobability measure. Since the integrands are bounded above by $0$, it follows from the reverse Fatou lemma that, along the subsequence, $\liminf_kV_k\le\Lambda_\nu(\mu_\infty)\le J(\nu)$. Hence $\limsup_nn^{-1}\log(e_n/n!)\le\inf_{m,M}V_{m,M}\le\liminf_kV_k\le J(\nu)$ almost surely.
\end{proof}

\begin{corollary}\label{cor:quarter}
Let $L_i<R_i$ be the smaller and the larger of two independent uniform points of $(0,1)$, independently for $i\ge1$. Then $J(\nu)=\log\frac14$, attained by the distribution with distribution function $a^\ast(x)=\sin^2(\pi x/2)$, and almost surely
\[
\lim_{n\to\infty}\Bigl(\frac{e_n}{n!}\Bigr)^{1/n}=\frac14 .
\]
\end{corollary}

\begin{proof}
\emph{Value.} Let $\mu^\ast$ have distribution function $a^\ast$, and hence density $\frac\pi2\sin\pi x$. Since $\sin^2A-\sin^2B=\sin(A+B)\sin(A-B)$, it follows that $\mu^\ast([L,R])=\sin(\pi S/2)\sin(\pi D/2)$, where $S=L+R$ and $D=R-L$. The density of $D$ is $2(1-d)$ on $(0,1)$, and that of $S$ is $\min(s,2-s)$ on $(0,2)$, so that
\[
\Lambda_\nu(\mu^\ast)=\int_0^12(1-d)\log\sin\frac{\pi d}2\,\mathrm dd+2\int_0^1s\log\sin\frac{\pi s}2\,\mathrm ds=2\int_0^1\log\sin\frac{\pi s}2\,\mathrm ds=-2\log2 .
\]

\emph{Optimality.} Let $g(t)=\mathbb{E}_\nu\bigl[\mathbf 1\{L\le t\le R\}/\mu^\ast([L,R])\bigr]$. For $0<t<1$, put $u=\tan(\pi L/2)$, $v=\tan(\pi R/2)$ and $\tau=\tan(\pi t/2)$. Then $\mu^\ast([L,R])=\frac12(\cos\pi L-\cos\pi R)=(v^2-u^2)/\{(1+u^2)(1+v^2)\}$ and $\mathrm dL\,\mathrm dR=(2/\pi)^2\,\mathrm du\,\mathrm dv/\{(1+u^2)(1+v^2)\}$, so that
\[
g(t)=\frac8{\pi^2}\int_0^{\tau}\!\!\int_{\tau}^{\infty}\frac{\mathrm dv\,\mathrm du}{v^2-u^2}
=\frac4{\pi^2}\int_0^{\tau}\frac1u\log\frac{\tau+u}{\tau-u}\,\mathrm du
=\frac4{\pi^2}\int_0^1\frac1w\log\frac{1+w}{1-w}\,\mathrm dw=\frac4{\pi^2}\cdot\frac{\pi^2}4=1,
\]
where the last integral is equal to $2\sum_{k\ \mathrm{odd}}k^{-2}$, and $g(0)=g(1)=0$. For any subprobability measure $\mu$, it follows from Jensen's inequality and Tonelli's theorem that
\[
\Lambda_\nu(\mu)-\Lambda_\nu(\mu^\ast)=\mathbb{E}_\nu\log\frac{\mu([L,R])}{\mu^\ast([L,R])}\le\log\mathbb{E}_\nu\frac{\mu([L,R])}{\mu^\ast([L,R])}=\log\int g\,\mathrm d\mu\le\log\mu\bigl((0,1)\bigr)\le0 .
\]
Hence $J(\nu)=-2\log2$, and Theorem \ref{thm:limit} applies. Uniqueness of the maximiser is shown next. If $\mu$ also attains $J(\nu)$, all the inequalities in the display are equalities. Since the logarithm is strictly concave, the first forces $\mu([L,R])/\mu^\ast([L,R])$ to be constant $\nu$-almost surely, and the constant is $1$, since $\Lambda_\nu(\mu)=\Lambda_\nu(\mu^\ast)$. As $\nu$ has a positive density on $\{0<L<R<1\}$, $\mu([l,r])=a^\ast(r)-a^\ast(l)$ for almost all $0<l<r<1$, and hence, by monotone limits, for every such pair, so that $\mu$ and $\mu^\ast$ agree on $(0,1)$. The last inequality forces $\mu((0,1))=1$, and therefore $\mu$ has no mass at $0$ or $1$, and $\mu=\mu^\ast$.
\end{proof}

Convergence in probability depends only on the distribution of \(P_n\)
for each \(n\), and Corollary \ref{cor:quarter} therefore gives
\((e_n/n!)^{1/n}\to\frac14\) in probability also when the intervals are
drawn afresh for each \(n\), as in the question of \citet[Section 7:
``Is there a constant \(c>0\) such that whp
\((e(P_n)/n!)^{1/n}\to c\)?'']{McDiarmidPenmanIliopoulos2018}. Their
closed intervals, under strict order, differ from the present regions
only on a null set, and their bound \(2^{-6}\) is replaced by the limit
\(\frac14\). The same value was obtained independently by
\citet{Nicolay2026}, who also showed that the \(n\)th root of the mean
of \(e_n/n!\) tends to \(\frac12\).

The upper bound of \citet{KahnKim1995}, \(e(P)\le2^{nH(\bar G)}\), along
with \(H(G)+H(\bar G)=\log_2n\) \citep[Section
2]{McDiarmidPenmanIliopoulos2018}, gives
\(n^{-1}\log(e(P)/n!)\le J_n+\log n-n^{-1}\log n!\le J_n+1\), where
\(J_n\) is as in Lemma \ref{lem:box}. In combination with Lemma
\ref{lem:box}, the entropy bounds thus confine \(n^{-1}\log(e_n/n!)\) to
a window of width less than one above \(J_n\), i.e.~\((e_n/n!)^{1/n}\)
to within a factor \(e\). Since
\(J_n\ge n^{-1}\sum_i\log\{a(R_i)-a(L_i)\}\) for any non-decreasing
\(a\), it follows from the proof of the lower bound that
\(\liminf_nJ_n\ge J(\nu)\) under the hypothesis of the second part of
Theorem \ref{thm:limit}. In addition \(J_n\le n^{-1}\log(e_n/n!)\), so
that \(J_n\to J(\nu)\) almost surely. In terms of the graph entropy this
is Corollary 3 of \citet{Nicolay2026}. Theorem \ref{thm:limit} thus
shows that the lower end of the window is attained to exponential order,
which in terms of the graph entropy is the expansion in the same
corollary. The rate is given by the population problem \(J(\nu)\), and
its value for uniform endpoints by Corollary \ref{cor:quarter}.

\emph{Reading for inference.} By Lemma \ref{lem:box} the volume of the
support of the fiducial vector \(U^\ast\) is never smaller than the
maximised nonparametric likelihood of the sample. Let the censoring
intervals have finite endpoints and be independent, having a common
distribution under which the left or the right endpoint has no atoms.
The two quantities then have the same exponential rate \(J(\nu)\) by
Theorem \ref{thm:limit}, since the maximised likelihood \(e^{nJ_n}\)
lies between \(\prod_i\{a(R_i)-a(L_i)\}\), for any fixed non-decreasing
\(a\) with values in \([0,1]\), and \(e_n/n!\), and \(J_n\to J(\nu)\)
almost surely as shown above. To this order the number of consistent
orderings is \(n!\) times the exponential of \(n\) times the maximal
expected log-likelihood. The maximising distribution,
\(\sin^2(\pi x/2)\) in the case of uniform endpoints, is the population
counterpart of Turnbull's estimator for this design. Exact observations,
for which \(L=R\), are not covered by the theorem, nor are left- and
right-censored observations, which have an infinite endpoint.

\emph{Finite samples.} The convergence is slow. For samples with uniform
endpoints, counted exactly by the recurrence of Section \ref{sec:alg},
the mean of \(n^{-1}\log(e_n/n!)\) was \(-0.45\), \(-0.64\), \(-0.78\)
and \(-0.93\) for \(n=10\), \(20\), \(40\) and \(60\) (40, 40, 30 and 12
samples), as against the limit \(\log\frac14=-1.386\). Most of this
distance is due to the maximised likelihood of the sample, which exceeds
the population value at these sizes. The gap \(n^{-1}\log(e_n/n!)-J_n\),
which is forced to zero by Theorem \ref{thm:limit}, had means \(0.25\),
\(0.24\), \(0.23\), \(0.22\) and \(0.22\) for \(n=10\) to \(50\) in
steps of \(10\). These lie inside the window \([0,1)\) left by the
entropy bounds. Here \(J_n\) was computed by the iterations of
\citet{Turnbull1976}, which increase the likelihood, so that the gaps
shown are upper bounds (Section S6 of the supplement).

\section{Parity and congruences}\label{sec:arith}

This section gives the arithmetic consequences of the site formula. They
have no direct inferential use, but show where the difficulty in exact
computation lies, since a single binary digit of the count is easy to
compute, while the residues modulo larger primes carry the reduction for
semiorders in Section \ref{sec:complexity}.

\begin{theorem}[parity]\label{thm:parity}
Let $M$ be the $n\times(2c-1)$ matrix with entry $1$ where the element of the row may use the site of the column, and $0$ elsewhere. Then $e(P)\equiv\det\bigl(MM^{\mathsf T}\bigr)\pmod 2$, and the parity of the number of consistent orderings is computed in $O(n^2c+n^3)$ operations.
\end{theorem}

\begin{proof}
In Corollary \ref{cor:expansion} the term of an assignment is even as soon as some cell receives two or more elements. From this it follows that $e(P)$ is congruent modulo $2$ to the number of injective maps that send each element to a site it may use. This number is $\sum_S\operatorname{per}(M_S)$ over the sets $S$ of $n$ columns, where $M_S$ is the square submatrix on these columns. Modulo $2$ a permanent is equal to a determinant, and a determinant to its own square, so that the sum is congruent to $\sum_S\det(M_S)^2$, which is $\det(MM^{\mathsf T})$ by the Cauchy--Binet formula.
\end{proof}

For congruences modulo an odd prime the data will now be given as
distinct types and their multiplicities, and \(u(m)\) is the integer in
\eqref{eq:twins}. Given a type \(e=(l,h)\), let \(K(e)\in\{0,1\}^c\) be
the indicator vector of the cells \(l+1,\dots,h\) and
\(\phi(e)\in\{0,1\}^{c-1}\) that of the boundaries \(l+1,\dots,h-1\),
and regard the type as an edge joining the nodes \(l\) and \(h\) in
\(\{0,1,\dots,c\}\). If \(c\) types form a spanning tree, the matrix
having rows \(K(e)\) has determinant \(\pm1\) (Lemma S4.2 in the
supplement).

\begin{theorem}[localisation]\label{thm:local}
Let $T=\{e_1,\dots,e_c\}$ be types with edges forming a spanning tree, $C$ the matrix with rows $K(e_1),\dots,K(e_c)$ and $\phi_T$ the $c\times(c-1)$ matrix with rows $\phi(e_1),\dots,\phi(e_c)$. Let $R$ be a finite set of further types, distinct from one another and from the types of $T$, and for $r\in R$ put
\[
\mu_r=K(r)\,C^{-1},\qquad \mu_0=(1,\dots,1)\,C^{-1},\qquad \psi_r=\phi(r)-\mu_r\phi_T,\qquad \pi=(1,\dots,1)-\mu_0\phi_T ,
\]
which are integer vectors. Let $\kappa\in\mathbb N^{c}$ and $\nu\in\mathbb N^{R}$, $|\kappa|=\sum_s\kappa_s$, and let $p$ be a prime with $p>c+|\kappa|$ and $p>\nu_r$ for all $r$. Give type $e_s$ the multiplicity $p-1-\kappa_s$ and type $r$ the multiplicity $\nu_r$. Then
\[
u(m)\equiv[x^{\nu}]\ \prod_{s=1}^{c}\Bigl(\mu_{0,s}-\sum_{r\in R}\mu_{r,s}x_r\Bigr)^{\kappa_s}\ \prod_{j=1}^{c-1}\Bigl(\pi_j-\sum_{r\in R}\psi_{r,j}x_r\Bigr)\pmod p,
\]
and the polynomial on the right has integer coefficients that do not depend on $p$.
\end{theorem}

In the proof (Section S4 of the supplement) the site formula is reduced
modulo \(p\), where \(1/(1-Z)\) becomes \((1-Z)^{p-1}\) up to terms that
make no contribution, the coefficient is extracted by a sum over
\(\mathbb F_p^c\), and this sum is evaluated after a unimodular change
of variables. A multiplicity \(p-1-\kappa\) thus acts, modulo \(p\), as
a multiplicity \(-1-\kappa\). When \(\kappa=0\) and there is a single
element of each of \(c-1\) further types \(r_1,\dots,r_{c-1}\), the
order \(P\) of \(cp-1\) elements satisfies, for any prime \(p>c\),
\begin{equation}
e(P)\equiv-\operatorname{per}(\Sigma)\pmod p,\qquad \Sigma\ \text{the matrix with rows }\psi_{r_1},\dots,\psi_{r_{c-1}}: \label{eq:sat}
\end{equation} the residues of these counts modulo all large primes are
those of minus a single fixed integer permanent.

\section{Complexity}\label{sec:complexity}

This section examines the relation between the counting problem and the
permanent. It was shown by \citet{Valiant1979} that the permanent of a
\(0/1\) matrix is \#P-complete, and a randomised polynomial-time
approximation was given by \citet{JerrumSinclairVigoda2004}. A \(0/1\)
matrix is said to have \emph{consecutive ones} if the ones in each row
occupy consecutive columns \citep{FulkersonGross1965}, and its bipartite
graph is then called convex \citep{Glover1967}. Such a matrix is called
\emph{monotone} if, in addition, the first and the last column of the
ones are both non-decreasing from row to row. A matrix having a zero row
has permanent \(0\), and is set aside. It was shown by
\citet{OkamotoUeharaUno2010} that counting perfect matchings is
\#P-complete for chordal bipartite graphs, a class that contains the
convex graphs, and the exact complexity was described as open for
monotone and for convex graphs by \citet{DyerJerrumMuller2017}. For a
matrix \(A\) of \(d\) rows, write \(\operatorname{inj}(A)\) for the
number of injective maps from rows to columns that use only entries
equal to one, which for a square matrix is \(\operatorname{per}(A)\).

\subsection{Interval orders}\label{interval-orders}

Let \(A\) have \(d\ge1\) rows and \(v\) columns, where row \(i\) has its
ones in the columns \(a_i,\dots,b_i\), and \(a_i\le b_i\). For an
integer \(t\ge0\) let \(P_t\) be the data consisting of \(t\) exact
observations tied at each time \(j=1,\dots,v\), one exact observation at
each time \(j+\tfrac12\), \(j<v\), and the regions
\((a_i-\tfrac12,b_i]\), \(i=1,\dots,d\). On the grid \(0,\dots,2v-1\)
these are \(t\) elements of unit type \((2j-2,2j-1)\) for every column
\(j\), one of unit type \((2j-1,2j)\) for every \(j<v\), and one of type
\((2a_i-2,2b_i-1)\) for every row.

\begin{theorem}[consecutive-ones permanents from interval orders]\label{thm:io}
Let $Q(y)=\sum_{\varphi}\prod_{j=1}^{v}y^{(\lambda_j(\varphi))}$, the sum over all maps $\varphi$ from rows to columns with $a_i\le\varphi(i)\le b_i$, where $\lambda_j(\varphi)$ is the number of rows sent to column $j$. Then

(a) $e(P_t)=(t!)^v\,Q(t+1)$ for every $t\ge0$.

(b) $Q$ is a polynomial of degree at most $d$, $Q(0)=0$ and $Q(-1)=(-1)^d\operatorname{inj}(A)$.

(c) $\displaystyle\operatorname{inj}(A)=(-1)^{d+1}\sum_{i=2}^{d+1}(-1)^i\binom{d+1}{i}\frac{e(P_{i-2})}{((i-2)!)^{v}}$.

In particular the permanent of a $d\times d$ matrix with consecutive ones is computed in polynomial time from the numbers of consistent orderings of the $d$ data sets $P_0,\dots,P_{d-1}$, each of at most $d^2+d-1$ observations.
\end{theorem}

\begin{proof}
(a) Let $\mathcal R_j$ be the set of rows $i$ for which $a_i\le j\le b_i$, and $\mathcal R'_j=\mathcal R_j\cap\mathcal R_{j+1}$ the set for which $a_i\le j<b_i$. The row element $(2a_i-2,2b_i-1)$ may use cell $2j-1$ exactly when $i\in\mathcal R_j$, and cell $2j$, boundary $2j-1$ and boundary $2j$ exactly when $i\in\mathcal R'_j$. All other elements are treated as private. As in the proof of Proposition \ref{prop:gamma}, cell $2j-1$ contributes $t!\,(1-Z_{\mathcal R_j})^{-(t+1)}$ and cell $2j$ contributes $(1-Z_{\mathcal R'_j})^{-2}$, which cancels against the factors of the boundaries $2j-1$ and $2j$. Hence $e(P_t)=(t!)^v$ times the coefficient of the product of the row variables in $\prod_j(1-Z_{\mathcal R_j})^{-(t+1)}$, which is $Q(t+1)$. (b) Each $y^{(\lambda)}$ has degree $\lambda$, and $\sum_j\lambda_j(\varphi)=d$. All terms have a factor that vanishes at $y=0$. At $y=-1$, $y^{(0)}=1$, $y^{(1)}=-1$ and $y^{(\lambda)}=0$ for $\lambda\ge2$, so that only the injective $\varphi$ remain, with the common value $(-1)^d$. (c) Again, the $(d+1)$th difference of $Q$ vanishes, the term $Q(0)$ is zero, and $Q(i-1)=e(P_{i-2})/((i-2)!)^v$ for $i\ge2$. For $v=d$ and $t\le d-1$ there are at most $d^2+d-1$ elements.
\end{proof}

Ties are not needed. Spreading the tied observations and perturbing the
row regions gives data with distinct endpoints and exactly \(Q(t+1)\)
consistent orderings, and for monotone \(A\) no row region then contains
another (Remark S5.1 in the supplement). From this and Theorem
\ref{thm:toperm} it follows that counting the consistent orderings of
interval-censored data and computing the permanent of consecutive-ones
\(0/1\) matrices are polynomial-time equivalent.

\subsection{Semiorders}\label{semiorders}

An interval order is called a \emph{semiorder} if it has no elements
\(a\prec b\prec c\) along with a fourth element unrelated to all three,
and by the theorem of \citet{ScottSuppes1958} the semiorders are the
orders of regions of equal length. However, the data in Theorem
\ref{thm:io} are not of this kind, since the row regions contain many
exact observations. For semiorders the reduction will now go through
Theorem \ref{thm:local}. In Theorem \ref{thm:semi} the semiorders are
produced as families of non-nesting integer regions. A representation by
regions of equal length exists by the theorem of Scott and Suppes, but
is not constructed here.

\begin{theorem}[monotone permanents from semiorders]\label{thm:semi}
Let $A$ be a monotone $d\times d$ matrix without zero rows and $c=2d^2+2d+5$. For every prime $p>c+d$ there is a semiorder $P_p$ with $pc-1$ elements, given by $2c-1$ explicit types with multiplicities $m_e<p$ that are computed from $A$ in polynomial time, such that
\[
\operatorname{per}(A)\equiv(-1)^d\,e(P_p)\,\Bigl(\prod_em_e!\Bigr)^{-1}\pmod p ,
\]
the inverse being taken modulo $p$. Consequently $\operatorname{per}(A)$ is computed in polynomial time from the numbers of linear extensions of $d$ semiorders $P_p$, with $p$ ranging over the $d$ smallest primes above $c+d$. These primes are below $(c+d)^3$, and each semiorder has $O(d^8)$ elements.
\end{theorem}

\begin{proof}[Sketch of proof]
Section S5 of the supplement contains the full proof. Label the nodes $0,\dots,c$ as low and high, alternating in a suitable pattern. As tree types, take the $c$ edges of a path that zigzags between low and high nodes, and as further types take a type for each inner node, chosen so that the $2c-1$ types are pairwise non-nesting. Thus the order is a semiorder for all multiplicities.

For this design the vectors in Theorem \ref{thm:local} are explicit. Here $\pi=0$, each $\psi_r$ is minus a unit vector, and $\mu_r$ is, up to signs, the indicator of an interval in the path. Let $\kappa$ be the indicator of a set $J$ of $d$ path positions, and let $\nu=2$ on a set $\mathcal Q$ of $d$ further types and $1$ elsewhere. The coefficient in Theorem \ref{thm:local} is then $(-1)^d\prod_{s\in J}\varepsilon_s$ times the permanent of the $0/1$ matrix recording which positions of $J$ lie in the intervals of the types of $\mathcal Q$, where $\varepsilon_s=-1$ at odd and $+1$ at even path positions. In the embedding of Lemma S5.4 of the supplement only even positions are used, so that the sign is $(-1)^d$. A labelling in which $c=2d^2+2d+5$ realises any monotone $d\times d$ matrix in this way. Since $0\le\operatorname{per}(A)\le d!$, it is determined by residues modulo $d$ primes above $c+d$, and a Chebyshev-type bound \citep{Nair1982} provides these primes below $(c+d)^3$.
\end{proof}

Theorems \ref{thm:io} and \ref{thm:semi} are polynomial-time Turing
reductions, and hold without any hypothesis. Whether they make the
counting problems \#P-hard depends on the complexity of the permanent
for the two matrix classes, which is left open in the published
literature \citep{DyerJerrumMuller2017}. A preprint of
\citet{LiuMeng2026}, not yet published in a journal, states two results
in Theorem 1.1(i) and Corollary 1.2. The first is that exact counting of
perfect matchings is \#P-complete under polynomial-time Turing
reductions on monotone graphs, i.e.~bipartite permutation graphs.
Secondly, for non-decreasing endpoint sequences \(a\) and \(b\),
computing the number of permutations \(\sigma\) for which
\(a_i\le\sigma(i)\le b_i\) for all \(i\) is \#P-complete under the same
reductions. Hardness is stated to hold when the representation is part
of the input. This number is the permanent of the monotone matrix having
rows \(a_i,\dots,b_i\), so that the hypothesis of the following
corollary is literally their Corollary 1.2, the matrix being given by
its endpoint sequences.

\begin{corollary}[conditional on Theorem 1.1(i) and Corollary 1.2 of the preprint of Liu and Meng]\label{cor:sharpP}
Suppose that computing the permanent of monotone $0/1$ matrices, given by the non-decreasing sequences of the first and last columns of their rows, is \#P-hard under polynomial-time Turing reductions. Then, under polynomial-time Turing reductions, the following hold.
(a) Counting the linear extensions of semiorders is \#P-complete.
(b) Counting the linear extensions of interval orders, i.e. the orderings consistent with interval-censored data, is \#P-complete, also when all endpoints are distinct and no censoring interval contains another censoring interval. The exact observations lie inside the censoring intervals, so these data in general do not form a semiorder.
\end{corollary}

\begin{proof}
Membership in \#P holds since a permutation may be checked against \eqref{eq:order} in polynomial time. A monotone matrix having a zero row has permanent $0$. For the others, (a) is given by Theorem \ref{thm:semi}, and (b) by Theorem \ref{thm:io} and the remark after it. Polynomial-time Turing reductions compose.
\end{proof}

\emph{Reading for inference.} By adding the observations successively it
is found that \(e(P)=\prod_{i=1}^{n}i\,\varrho_i\), where \(\varrho_i\)
is the probability that a uniformly distributed consistent ordering of
the first \(i-1\) observations and an unrestricted further observation
is consistent with region \(i\) for the latter. Exact probabilities
under the equal weighting are therefore at least as hard to compute as
the count, and by Theorem \ref{thm:io} as hard as the consecutive-ones
permanent, unconditionally. Under the hypothesis of Corollary
\ref{cor:sharpP}, they cannot be computed by a polynomial-time algorithm
for all data unless the functions in \#P are computable in polynomial
time. This holds even when the order of the regions in the data is a
semiorder, although the family augmented by the unrestricted further
observation need not be a semiorder. Sampling, as in the works cited in
Section \ref{sec:intro}, or approximate counting will then in general be
necessary. Exact computation remains possible as long as the overlap of
the censoring intervals keeps the state of Proposition
\ref{prop:unitpass} small, whatever the number of exact observations.

\section{Conclusion}\label{conclusion}

This paper focused on the number of orderings consistent with
interval-censored data, on which the probabilities under the equal
weighting behind nonparametric fiducial inference and rank tests depend.
Here the number was written as a coefficient of a rational generating
function, in which the factors correspond to the cells and boundaries of
the grid of endpoints. Exact, left-censored and right-censored
observations, and nested-or-disjoint regions, were counted in closed
form or by a single counter. In general, the count is computed by a
recurrence in modular arithmetic, in which the state is set by the
censoring intervals open simultaneously and not by the number of exact
observations.

With the recurrence, the number was obtained for a group of 277
patients, an integer of 87 digits if tied exact times are kept in a
fixed order, and from it the expected fiducial bounds for the survival
function. For a group of 454 patients the 224-digit integer and the
corresponding expectations were obtained from a supplied program alone,
which was written independently of an earlier implementation that is not
supplied, and the two agree in all 243 residues. The removal of a class
that brings this group within reach of an ordinary processor originated
in this program.

Random censoring intervals were then considered, independent and having
a common distribution, finite endpoints, and left or right endpoints
without atoms. For these it was shown that the proportion of consistent
orderings is almost surely \(\exp\{nJ+o(n)\}\), where \(J\le0\) is the
maximal expected nonparametric log-likelihood. This proportion decays
exponentially if \(-\infty<J<0\), and faster than exponentially if
\(J=-\infty\). For uniform endpoints \(J=-\log4\), as also found by
\citet{Nicolay2026}. By the entropy bounds of Kahn and Kim, the
logarithm of the proportion, divided by \(n\), exceeds the maximised
nonparametric log-likelihood per observation by less than one for every
sample. It was also shown that exact computation is polynomial-time
equivalent to the permanent of consecutive-ones \(0/1\) matrices, and
that, for semiorders, the count determines the permanent of monotone
matrices. In the published literature the exact complexity of these
permanents is open. If the \#P-completeness stated in the preprint of
Liu and Meng is confirmed, exact probabilities under the equal weighting
will be \#P-hard already when the order of the regions is a semiorder.
By contrast, the parity of the count is a determinant over the field of
two elements.

\begin{acks}[Acknowledgements]
Claude (Opus 5.5 and 5.6, Sonnet 5.5 and Fable 5.2; Anthropic, claude.ai) and Gemini 4 Neon (Google, gemini.google.com) were used in November and December 2026 to assist in developing, writing and checking the proofs, in writing and editing the text, and in programming, numerical checks and literature searches. Full responsibility is taken for the content of the paper.
\end{acks}

\section*{Competing interests}

The author declares none.

\section*{Funding}

This work received no specific grant from any funding agency, commercial
or not-for-profit sectors.

\section*{Data availability}

The data are the data set IR\_diabetes of the R package icenReg
\citep{AndersonBergman2017}. The programs, data and outputs behind the
reported numbers are in the folder \texttt{checks} of the supplementary
material.

\begin{supplement}
\stitle{Supplement to ``Linear extensions of interval orders: exact counting, a limit theorem and complexity''}
\sdescription{The supplement contains the proofs omitted from the paper (Propositions \ref{prop:solved} and \ref{prop:unitpass}, the form \eqref{eq:gaptype} for distinct endpoints, Theorems \ref{thm:local} and \ref{thm:semi} with the zigzag design, the remark on distinct endpoints after Theorem \ref{thm:io}), the cut and uncrossing relations, the details of the computations for the two groups of patients along with the files holding the exact fractions behind Table \ref{tab:fid}, the report of the numerical tests of the statements, and the folder of programs, data, residues and outputs.}
\end{supplement}

\bibliographystyle{plainnat}
\bibliography{interval_order_counting.bib}

\end{document}


\maketitle

This supplement contains the proofs omitted from the paper, two further relations, the details of the computations for the two groups of patients, and the report of the numerical tests. Sections, statements and equations of the supplement carry the prefix S, and all other numbers refer to the paper. Throughout, the notation of the paper is used. The data are a family of elements \(x\) with types \((l_x,h_x)\) on a grid \(0,\dots,c\), and \(x\prec y\) exactly when \(h_x\le l_y\). As in the paper, \(e(P)\) is the number of consistent orderings (linear extensions), \(K_k\) is the set of elements with \(l_x<k\le h_x\), \(F_j=K_j\cap K_{j+1}\), and \(u(m)=e(P)/\prod_em_e!\) for a family with \(m_e\) elements of type \(e\). Programs, data and outputs referred to are in the folder \texttt{checks}, which is part of the supplementary material and is listed in Section \ref{sec:files}.

\section{Data counted in closed form; the cut and uncrossing relations}\label{sec:S1}

Propositions \ref{prop:rc}, \ref{prop:counter} and \ref{prop:laminar} are parts (a), (b) and (c) of Proposition 2.1 of the paper.

Suppose that every element is right-censored or of unit type, as for exact and right-censored observations.

\begin{proposition}[exact and right-censored data]\label{prop:rc}
Let the family consist of $q_k$ elements of unit type $(k-1,k)$, $k=1,\dots,c$, and of right-censored elements $r_1,\dots,r_s$ of types $(l_1,c),\dots,(l_s,c)$ with $l_1\ge l_2\ge\dots\ge l_s$. Then
\[
e(P)=\prod_{k=1}^{c}q_k!\ \prod_{i=1}^{s}\Bigl(i+\sum_{k>l_i}q_k\Bigr).
\]
\end{proposition}

\begin{proof}
Insert the elements one at a time in decreasing order of the threshold $\theta$, where $\theta=l$ for a right-censored element $(l,c)$ and $\theta=k-\tfrac12$ for a unit element $(k-1,k)$, the right-censored elements in the order $r_1,\dots,r_s$. A linear extension of the family restricts to a linear extension of the elements inserted so far, so $e(P)$ is the number of ways to carry out all insertions. When $r_i$ is inserted, the elements present are $r_1,\dots,r_{i-1}$ and the unit elements with $k>l_i$. By (2.1) of the paper a right-censored element is below nothing, and it is above a unit element $(k-1,k)$ only if $k\le l_i$; so $r_i$ is unrelated to all elements present and can take any of the $i+\sum_{k>l_i}q_k$ positions. When a unit element of cell $k$ is inserted, the elements present are unit elements of cells $k'\ge k$ and right-censored elements with $l\ge k$. It is below all of them except its twins. Its twins already present are below the same elements, hence occupy the first positions, and the new element takes one of $t+1$ positions among them, $t$ being their number. Over the $q_k$ twins of cell $k$ this gives the factor $q_k!$.
\end{proof}

With left-censored elements as well, one number has to be carried along. Give a left-censored element \((0,h)\) the threshold \(\theta=h\), and keep \(\theta=l\) and \(\theta=k-\tfrac12\) as above. Insert in decreasing order of \(\theta\), and at equal \(\theta\) insert right-censored elements before left-censored ones. Call the right-censored and unit elements \emph{anchors}. A type that fits two of the three descriptions, namely \((0,1)\), \((c-1,c)\) or \((0,c)\), may be given either; the proofs below use only the relations (2.1) of the paper of the kind chosen.

\begin{proposition}[one-counter recursion]\label{prop:counter}
Let every element be treated as left-censored, as right-censored or as of unit type, with $q_k$ elements treated as of unit type $(k-1,k)$. Define $f_0(0)=1$ and, when the $(i+1)$th element in the above order is inserted,
\begin{align*}
\text{left-censored:}\quad & f_{i+1}(b+1)=(b+1)\,f_i(b),\\
\text{unit:}\quad & f_{i+1}(b)=\sum_{b'\ge b}f_i(b'),\\
\text{right-censored:}\quad & f_{i+1}(b)=\sum_{b'\ge b}f_i(b')+(i-b)\,f_i(b),
\end{align*}
for $0\le b\le i+1$, all other values being zero. Then $e(P)=\prod_kq_k!\,\sum_bf_n(b)$. With running sums the recursion takes $O(n^2)$ additions and multiplications of integers.
\end{proposition}

\begin{proof}
Let $P'$ be $P$ with each set of unit twins made into a chain, a later inserted twin below an earlier one. Twins have the same relations to all other elements, so each linear extension of $P'$ corresponds to $\prod_kq_k!$ linear extensions of $P$, and it suffices to show that $\sum_bf_n(b)=e(P')$. Let $f_i(b)$ be the number of linear extensions of the first $i$ elements in which exactly $b$ elements stand before the first anchor ($b=i$ when there is no anchor). By (2.1) of the paper, left-censored elements are above nothing and right-censored elements are below nothing. A left-censored $(0,h)$ is below a right-censored $(l,c)$ if and only if $h\le l$, and below a unit $(k-1,k)$ if and only if $h\le k-1$. Likewise, a unit $(k-1,k)$ is below a right-censored $(l,c)$ if and only if $k\le l$. Consider the insertion of an element into a linear extension of the $i$ elements present, all of which have threshold at least its own.

A left-censored element $(0,h)$: the anchors present are right-censored with $l\ge h$ (those with $l=h$ were inserted first) or unit with $k\ge h+1$, so the new element is below every anchor and unrelated to the left-censored elements. It takes one of the $b+1$ positions before the first anchor, and $b$ becomes $b+1$.

A unit element $(k-1,k)$: the anchors present are unit with $k'\ge k$, below which it lies in $P'$, or right-censored with $l\ge k$, below which it lies; the left-censored elements present have $h\ge k$ and are unrelated to it. It takes a position with $b'\le b$ elements before it and becomes the first anchor; every $b'\in\{0,\dots,b\}$ occurs once.

A right-censored element $(l,c)$: the unit elements present have $k>l$ and the left-censored ones have $h>l$, so it is unrelated to everything present and takes any of the $i+1$ positions. Each position with $b'\le b$ elements before it makes it the first anchor; the remaining $i-b$ positions leave $b$ unchanged.

These three cases give the three lines of the recursion.
\end{proof}

Current-status data, in which every observation is left- or right-censored, are the case without unit elements. Proposition \ref{prop:rc} agreed with enumeration on 500 of 500 random families, and Proposition \ref{prop:counter} on 500 of 500 families with left- and right-censored elements and on 500 of 500 with all three kinds (\(n\le10\), \(c\le7\), ties included). With the types that fit two descriptions classified at random, Proposition \ref{prop:counter} agreed on 1500 of 1500 further families and Proposition \ref{prop:rc} on 496 of 496.

\emph{Nested or disjoint regions.}

Two regions are \emph{disjoint} when one precedes the other in (2.1) of the paper, and \emph{nested} when one contains the other (equal regions included).

\begin{proposition}[nested-or-disjoint regions]\label{prop:laminar}
Let every two regions be nested or disjoint. Number the elements so that a region is never properly contained in a later one, and let $d_i$ be the number of elements $i'>i$ whose region is contained in region $i$ (equal regions included). Then $e(P)=\prod_{i=1}^n(1+d_i)$.
\end{proposition}

\begin{proof}
By induction on $n$. Every other region is contained in region $1$ or disjoint from it, since by the numbering none contains it properly, and a region equal to it is contained in it. An element $y$ disjoint from region $1$ is below or above element $1$, and then also below or above every element whose region lies inside region $1$. Hence in each linear extension of the other $n-1$ elements the $d_1$ elements inside region $1$ are consecutive, after every element below $1$ and before every element above $1$. Element $1$ is unrelated to them and may be put into any of the $d_1+1$ positions among them, and nowhere else. So $e(P)=(1+d_1)\,e(P\setminus\{1\})$, and the remaining family satisfies the hypothesis with the same numbers $d_2,\dots,d_n$.
\end{proof}

This formula agreed with enumeration on 400 of 400 random families of this kind (\(n\le10\)).

\emph{Cut and uncrossing relations.}

For a grid value \(j\) and a family \(X\), let \(X\cup\tau_j\) denote the family obtained in three steps. A new grid value \(j'\) is placed immediately after \(j\), every left endpoint equal to \(j\) is moved to \(j'\), and an element \(\tau_j\) of type \((j,j']\) is added. No relation among the elements of \(X\) changes, because \(h_x\le j\) holds exactly when \(h_x\le j'\) does for the old values. This new element is above \(y\) exactly when \(h_y\le j\), and below \(y\) exactly when \(l_y\ge j\) (in the old numbering). It is thus a point placed after every region that ends at \(j\) and before every region that starts there. Refinements at different grid values do not interfere.

\begin{proposition}[cut and uncrossing]\label{prop:cut}
Write $E(\cdot)$ for the number of consistent orderings of a family, and $(l,h)$ for an element of that type.

(a) For $l<j<h$,
\[
E\bigl(X\cup(l,h)\bigr)=E\bigl(X\cup(l,j)\bigr)+E\bigl(X\cup(j,h)\bigr)-E\bigl(X\cup\tau_j\bigr).
\]

(b) For $a<c'<b<d$,
\begin{align*}
E\bigl(X\cup(a,b)\cup(c',d)\bigr)={}&E\bigl(X\cup(a,d)\cup(c',b)\bigr)+E\bigl(X\cup(a,c')\cup(b,d)\bigr)\\
&-E\bigl(X\cup(a,c')\cup\tau_b\bigr)-E\bigl(X\cup(b,d)\cup\tau_{c'}\bigr)+E\bigl(X\cup\tau_b\cup\tau_{c'}\bigr).
\end{align*}
\end{proposition}

\begin{proof}
(a) Let $x$ be the additional element and consider orderings of the elements of $X$ and $x$. Let $\mathcal A$, $\mathcal A_1$, $\mathcal A_2$ be the sets of orderings consistent when $x$ has type $(l,h)$, $(l,j)$, $(j,h)$. Shrinking the region of $x$ only adds relations, so $\mathcal A_1,\mathcal A_2\subseteq\mathcal A$. If an ordering in $\mathcal A$ is in neither, then some $y$ with $l_y\ge j$ stands before $x$ and some $y'$ with $h_{y'}\le j$ stands after $x$; but then $y'\prec y$ while $y$ stands before $y'$, which is impossible. So $\mathcal A=\mathcal A_1\cup\mathcal A_2$. An ordering is in $\mathcal A_1\cap\mathcal A_2$ exactly when $x$ is after every $y$ with $h_y\le j$ and before every $y$ with $l_y\ge j$, and the relations of $x$ to elements with $h_y\le l$ or $l_y\ge h$ are among these; these are the relations of $\tau_j$. Inclusion and exclusion gives (a).

(b) Refine the grid at $b$ and at $c'$ throughout. Apply (a) to the first element at $c'$, to the second at $b$, and to $(a,d)$ at $c'$ and then at $b$. Writing a product for a family with two additional elements, and using that $E$ does not depend on which of the two carries which type,
\begin{align*}
(a,b)\,(c',d)&=\bigl[(a,c')+(c',b)-\tau_{c'}\bigr]\bigl[(c',b)+(b,d)-\tau_b\bigr],\\
(a,d)\,(c',b)&=\bigl[(a,c')+(c',b)+(b,d)-\tau_{c'}-\tau_b\bigr](c',b).
\end{align*}
Subtracting the second line and $(a,c')(b,d)$ from the first, the terms $(c',b)(b,d)$ and $(c',b)\tau_b$ cancel against their mirror images, and $-(a,c')\,\tau_b-\tau_{c'}\,(b,d)+\tau_{c'}\,\tau_b$ remains.
\end{proof}

In (b) the left side has two crossing regions, the first two terms on the right a nested and a disjoint pair. Relation (a) agreed with enumeration on 500 of 500 random cases and relation (b) on 500 of 500. Cutting every region at every boundary in its interior turns (a) into the expansion over sites of Corollary 3.2 of the paper.

\section{Distinct endpoints}\label{sec:S2}

This section proves the form (3.1) of the paper.

When all \(2n\) endpoints are distinct, the grid has \(c=2n-1\) cells and most sites cancel. Call cell \(k\) an LR cell if \(t_{k-1}\) is a left endpoint and \(t_k\) a right endpoint, and an RL cell if \(t_{k-1}\) is a right endpoint and \(t_k\) a left endpoint.

\begin{corollary}[distinct endpoints]\label{cor:gaptype}
If all endpoints are distinct, then
\[
e(P)=[z_1\cdots z_n]\ \frac{\prod_{k\ \mathrm{RL}}\bigl(1-Z_{K_k}\bigr)}{\prod_{k\ \mathrm{LR}}\bigl(1-Z_{K_k}\bigr)},
\]
and Theorem 3.3 of the paper holds with $S(N)$ the number of ways to give every element its own site, when every LR cell has $N$ sites and every RL cell one site, and an element may use the sites of the cells contained in its region.
\end{corollary}

\begin{proof}
If $t_j$ is the left endpoint of $x$, then $K_{j+1}=K_j\cup\{x\}$ and $F_j=K_j$; if it is the right endpoint of $x$, then $K_j=K_{j+1}\cup\{x\}$ and $F_j=K_{j+1}$. So the factor $1-Z_{F_j}$ of $\Phi$ cancels the factor of cell $j$ when $t_j$ is a left endpoint and that of cell $j+1$ when it is a right endpoint. A cell between two left endpoints or two right endpoints is cancelled once and disappears, an LR cell is not cancelled, and an RL cell is cancelled from both sides, which leaves $1-Z_{K_k}$ in the numerator. For the second statement the argument is that of Corollary 3.2 and Theorem 3.3 of the paper.
\end{proof}

\begin{example}
Consider the regions $(1,4]$, $(2,6]$, $(3,5]$, which overlap pairwise, so that $e(P)=6$. The only LR cell is $(3,4]$, there is no RL cell, and all three regions contain it: $S(N)=N(N-1)(N-2)$ and $(-1)^3S(-1)=6$.
\end{example}

On 400 of 400 random families with distinct endpoints (\(n\le7\)) the first statement of Corollary \ref{cor:gaptype} agreed with enumeration, and the second, with \(S\) computed as a permanent for \(N=0,\dots,n+1\), on 300 of 300 (\(n\le5\)).

\section{The recurrence, the removal of the last class and the two data sets}\label{sec:S3}

Propositions \ref{prop:unitpass} and \ref{prop:lastclass} are parts (a) and (b) of Proposition 4.2 of the paper; the gaps, shapes \(\epsilon_g\), classes and the sum \(W\) are those of Section 4 of the paper.

A sweep over the gaps \(g=1,\dots,G\) evaluates the sum \(W\). Shared elements with the same last gap \(\gamma'\) form a \emph{class}. Its started and unassigned elements are interchangeable for the rest of the sweep. A class is \emph{open} at gap \(g\) from the first gap of its first element to its last gap. The state is a vector \(u=(u_a)\) with one coordinate per open class. Each entry \(T[u]\) is a sum over all choices of a set \(U\) of started elements with \(u_a\) members in each class \(a\), and over all maps of the other started elements to gaps already processed, each within its range. The summand is the product of the factors \(\epsilon_g^{(\lambda_g)}\) of those gaps. Initially there is no open class and \(T=1\).

\begin{proposition}[unit-pass recurrence]\label{prop:unitpass}
Processing gap $g$ consists of three steps.

(i) For every class $a$, the $s_a$ elements of the class that start at $g$ enter unassigned: $T[u]$ moves to $T[u+s]$.

(ii) $T$ is replaced by $(1-D)^{-\epsilon_g}T$, where $(DT)[u]=\sum_a(u_a+1)\,T[u+1_a]$, the sum over the open classes with $u_a$ below the number of started elements of class $a$, and $1_a$ the unit vector of class $a$. For $\epsilon_g>0$ this is $\epsilon_g$ passes of the in-place update
\[
T[u]\leftarrow T[u]+\sum_a(u_a+1)\,T[u+1_a],
\]
taken in decreasing order of $u$ (so that $T[u+1_a]$ is already updated), and for $\epsilon_g<0$ it is $|\epsilon_g|$ passes of $T[u]\leftarrow T[u]-\sum_a(u_a+1)T[u+1_a]$ in increasing order of $u$.

(iii) For the class whose last gap is $g$, only the entries with $u_a=0$ are kept, and the coordinate is dropped.

After the last gap, $T=W$.
\end{proposition}

\begin{proof}
Steps (i) and (iii) follow from the definition of $T$: an element that starts at $g$ has not been assigned, and an element whose last gap is $g$ cannot be assigned later. For (ii), let $T'$ be the array after the elements sent to gap $g$ have been chosen. A term of $T'[u']$ with unassigned set $U'$ arises from a term of $T[u]$ with unassigned set $U\supseteq U'$, the elements of $U\setminus U'$ being sent to $g$ (which lies in the range of every started element of an open class), with the additional factor $\epsilon_g^{(|U\setminus U'|)}$. Each set $U$ with $u'_a+i_a$ members in class $a$ contains $\prod_a\binom{u'_a+i_a}{i_a}$ sets $U'$ with $u'_a$ members in each class, so
\[
T'[u']=\sum_{i\ge0}\epsilon_g^{(|i|)}\prod_a\binom{u'_a+i_a}{i_a}\,T[u'+i].
\]
On the other hand $D^{\lambda}T[u']$ is a sum over sequences of $\lambda$ classes. The sequences with $i_a$ occurrences of class $a$ number $\lambda!/\prod_ai_a!$, and each contributes $\prod_a(u'_a+1)\cdots(u'_a+i_a)\,T[u'+i]$. Therefore
\[
D^{\lambda}T[u']=\lambda!\sum_{|i|=\lambda}\prod_a\binom{u'_a+i_a}{i_a}T[u'+i].
\]
Hence $T'=\sum_{\lambda}\epsilon_g^{(\lambda)}D^{\lambda}T/\lambda!=(1-D)^{-\epsilon_g}T$, a finite series because $D$ is nilpotent on the array. Finally $(1-D)^{-\epsilon}$ is the $\epsilon$th power of $(1-D)^{-1}$ for $\epsilon>0$ and the $|\epsilon|$th power of $1-D$ for $\epsilon<0$. The array $S=(1-D)^{-1}T$ is the solution of $S=T+DS$, which the first update computes when $u$ decreases, and the second update is $T\leftarrow T-DT$ with old values on the right.
\end{proof}

\emph{Cost.} If \(M_a(g)\) elements of class \(a\) have started by gap \(g\) and \(\omega_g\) classes are open, the array at gap \(g\) has \(\prod_a(M_a(g)+1)\) entries and the sweep uses at most
\[
\sum_{g=1}^{G}|\epsilon_g|\ \omega_g\prod_{a\ \mathrm{open\ at}\ g}\bigl(M_a(g)+1\bigr)
\]
multiplications by integers not exceeding \(n\) and as many additions; here \(\sum_g|\epsilon_g|\le n+2c\). This cost is polynomial in \(n\) when the number of classes open at any gap is bounded, and exponential only in that number. That the count is tractable when few regions overlap is known \citep{EibenGanianKangasOrdyniak2019}: the parameter there is the treewidth of the incomparability graph, here the largest number of regions with a common point, less one, and exact observations count towards it. In the present recurrence exact observations change the shapes and not the state, and regions with a common last gap share one coordinate. No comparison of running times is made. Reflecting the line exchanges left and right endpoints, leaves \(e(P)\) unchanged and replaces classes of equal right endpoint by classes of equal left endpoint; the cheaper direction is used.

\emph{Exact integers.} All operations are additions and multiplications, so the sweep can be run modulo a prime. By (2.3) of the paper, replacing every shared region \((l,h)\) that is not already one-sided by \((0,h)\), or every such region by \((l,c)\), gives a family whose count is at least \(e(P)\). No enlarged shared region becomes a unit type, so that the numbers \(q_k\) are unchanged, and the count delivered by Proposition \ref{prop:counter}, divided by \(\prod_kq_k!\), bounds \(W\) from above. Residues modulo distinct primes whose product exceeds the bound determine \(W\) by the Chinese remainder theorem.

\emph{Removal of the last class.} Let \(\mathcal L\) be the linear functional on polynomials in variables \(y_1,\dots,y_G\) with \(\mathcal L\bigl(\prod_gy_g^{\lambda_g}\bigr)=\prod_g\epsilon_g^{(\lambda_g)}\). Expanding the product shows that \(W=\mathcal L\bigl(\prod_xY_x\bigr)\) with \(Y_x=y_{\gamma_x}+\dots+y_{\gamma'_x}\), the product over the shared elements.

\begin{proposition}[removal of the last class]\label{prop:lastclass}
(a) Let $A$ be a set of gaps, $S=\sum_{g\in A}y_g$ and $\mathrm E=\sum_{g\in A}\epsilon_g$. If $f$ is a homogeneous polynomial of degree $\delta$ in the variables $y_g$, $g\in A$, and $h$ a polynomial in the other variables, then $\mathcal L(S^kfh)=(\mathrm E+\delta)^{(k)}\,\mathcal L(fh)$.

(b) In the sweep of Proposition \ref{prop:unitpass} the class of the elements whose last gap is $G$ need not be stored. If $k$ of these elements start at gap $g$, then after step (i) every entry $T[u]$ is multiplied by $(\mathrm E_g+|u|+\rho_g)^{(k)}$, where $\mathrm E_g=\epsilon_g+\dots+\epsilon_G$, $|u|=\sum_au_a$ and $\rho_g$ is the number of shared elements that start after gap $g$. The $k$ elements are then discarded.
\end{proposition}

\begin{proof}
(a) $\mathcal L$ is a product of functionals of the single variables, so $h$ may be taken to be $1$, and by linearity $f$ a monomial $\prod_{g\in A}y_g^{\lambda_g}$ with $\sum_g\lambda_g=\delta$. For $g'\in A$, $\mathcal L(y_{g'}f)=(\epsilon_{g'}+\lambda_{g'})\,\mathcal L(f)$, because $a^{(\lambda+1)}=(a+\lambda)\,a^{(\lambda)}$. Summing over $g'$ gives $\mathcal L(Sf)=(\mathrm E+\delta)\mathcal L(f)$, and the general case follows by induction on $k$, as $S^{k-1}f$ is homogeneous of degree $\delta+k-1$.

(b) After step (i) at gap $g$, a term of $T[u]$ with unassigned set $U$ stands for a monomial in $y_1,\dots,y_{g-1}$. What remains of $\prod_xY_x$ is the product of three factors, namely the sums $y_g+\dots+y_{\gamma'_x}$ for $x\in U$, the $Y_x$ for the elements starting after $g$, and $S^k$ with $S=y_g+\dots+y_G$ for the $k$ elements in question. All of this is a polynomial in $y_g,\dots,y_G$, and apart from $S^k$ it is homogeneous of degree $|u|+\rho_g$. By (a) with $A=\{g,\dots,G\}$ the factor $S^k$ may be replaced by the number $(\mathrm E_g+|u|+\rho_g)^{(k)}$.
\end{proof}

Since the direction of the sweep is free, one of the two classes ``last gap \(G\)'' and ``first gap \(1\)'' can be removed. On 1500 random families (1090 with a non-empty last class) the recurrence with this removal agreed with enumeration in every case.

Tests of the recurrence were made on 1500 random families (\(n\le11\), \(c\le9\)), half of them with many unit elements, 247 of them with a negative shape. The recurrence, the recurrence on the reflected data and the recurrence modulo \(2^{31}-1\) agreed with enumeration in every case. So did the sum of Proposition 4.1 of the paper, evaluated term by term in the 1496 cases with at most eight shared elements. A compiled version with 31-bit primes and Chinese remaindering agreed on 300 of 300 further families.

\subsection*{The two groups of patients}\label{the-two-groups-of-patients}
\addcontentsline{toc}{subsection}{The two groups of patients}

As in the paper, the data are the data set IR\_diabetes of the R package icenReg \citep{AndersonBergman2017}, times from the onset of type 1 diabetes to diabetic nephropathy for 731 patients, for which the package documentation gives \citet{BorchJohnsen1985} as the reference. There are 277 women, of whom 237 have exact times and 40 have times known up to an interval \((L,R]\), and 454 men, with 358 exact times and 96 intervals. In each group the exact times take 35 distinct values, so there are many ties. Tied exact observations are twins, so (2.2) of the paper applies to them, and the counts are reported in the form \(C=e(P)/\prod_vm_v!\), where \(m_v\) is the number of exact observations at the value \(v\). Thus \(C\) counts the consistent orderings when tied exact observations are kept in a fixed order. It equals \(W\) of Proposition 4.1 of the paper, because in these data no censoring interval is a single cell, so that all unit elements are exact observations.

For the women the reflected sweep has 36 gaps with shapes between \(-1\) and \(24\), 15 classes, at most \(1\,451\,520\) states and \(1.51\times10^{9}\) multiply-adds per prime. The bound of the previous subsection is \(2^{295.2}\); eleven primes below \(2^{31}\) were used, of which ten already exceed the bound, and a twelfth as a check. This gives the 87-digit integer
\begin{align*}
C_{\mathrm{women}}={}&3702949148917448476345160807359171893833116\\
&83470377037126541680228350475885729971765248,
\end{align*}
with \(\log_{10}C_{\mathrm{women}}=86.568548\) to six decimals; \(e(P)=C\prod_vm_v!\) has 247 digits. On a laptop the whole computation takes about one second per prime.

For the men the sweep of Proposition \ref{prop:unitpass} would need \(8.0\times10^{10}\) states at its widest gap. Two programs were used.

\emph{The first implementation} evaluates the same Gamma-gap sum on a graphics processor and divides the work into independent tasks of small memory. It is not supplied with the paper; the file \texttt{checks/men\_times/gpu\_men.txt} contains the residues it produced for all nine counts modulo the 27 largest primes below \(2^{31}\). For the women it gave the same count as the program written for this paper, in every digit. Its residues of \(C\) at \(2^{31}-1\) were also reproduced by a second run of its own forward sweep on the data; that is not an independent check.

\emph{The second program}, \texttt{checks/men\_second/gsweep.c}, was written independently from the text of the paper (Sections 2.1 and 4, with Propositions 4.1 and 4.2(a)), without access to the code of the first implementation. It removes the last class by the identity that was introduced for this program and is stated in the paper as Proposition 4.2(b) and proved here as Proposition \ref{prop:lastclass}. Gaps of shape \(0\), which hold no element, are deleted first. The removed class then has 29 members in the reflected direction (30 when the further observation is left-censored), and the widest gap is left with \(5.6\times10^{8}\) states (\(7.5\times10^{8}\) for \(RC(12.5)\) and \(1.0\times10^{9}\) for \(RC(17.5)\)) and at most about \(8.8\times10^{11}\) multiply-adds per residue (\(1.2\times10^{12}\) and \(1.3\times10^{12}\)). On one processor core, the processor time (user and system) of a residue of the count was 17.0 to 18.6 minutes and that of a residue of six of the further counts 11.2 to 27.4 minutes, with a peak memory of about 2.1 GiB, essentially the array of \(5.6\times10^{8}\) four-byte residues. A residue of \(RC(12.5)\) took 15.6 to 27.8 minutes and 2.8 GiB, and one of \(RC(17.5)\) 16.6 to 29.4 minutes and 3.7 GiB. This spread comes from the load of the machine, on which up to three residues and other work ran at once. Processor times are given because the elapsed times recorded for 9 of the 243 runs disagree with the time stamps of their logs, as the process was paused or the machine suspended; the processor time is not affected by this (\texttt{checks/men\_times/timings.txt}, from the logs in \texttt{checks/men\_times/logs} and \texttt{checks/men\_second/logs}). For the women the same program returned the 87-digit count from 12 primes, with a 13th as a check, and the eight fractions, equal to those of \texttt{checks/out\_women.txt} (\texttt{checks/men\_times/women\_check\_times.out}). It agreed with enumeration on 600 random small data sets for each of two seeds, in both directions (\texttt{test\_seed1.out}, \texttt{test\_seed2.out}).

\emph{The count.} The second program computed \(C\) modulo all 27 primes. Since the bound is \(2^{777.3}\) and the product of any 26 of the primes exceeds \(2^{805.9}\), the 27 residues determine \(C\); the Chinese remainder theorem applied to them alone gives the integer, unchanged when any one prime is dropped (\texttt{checks/men\_second/crt\_second.py}). It has 224 digits,
\[
C_{\mathrm{men}}=47864220404629896010\ldots85373285300869004305367040000000,\qquad \log_{10}C_{\mathrm{men}}=223.680011
\]
to six decimals, \(e(P)\) has 527 digits, and the residues of the first implementation give the same integer.

\emph{The eight further counts} \(LC(t)\) and \(RC(t)\), \(t=12.5,17.5,22.5,27.5\), behind Table 1 of the paper. For the women all eight were computed by the program written for this paper (\texttt{run\_women.py}, output in \texttt{out\_women.txt}) and agree with the second program. Those for the men are reconstructed from the residues of the second program at all 27 primes (\texttt{men\_times/crt\_times.py}, output in \texttt{out\_men\_stored.txt}). All eight are below \(2^{786.1}\), the largest of the bounds given by Proposition \ref{prop:counter} for the eight augmented families (\texttt{out\_bound\_men.txt}), and each reconstruction is unchanged when any one prime is dropped. Each of the 243 residues of the second program, for the nine quantities at the 27 primes, equals that of the first implementation, so the two give the same nine integers. The exact expectations are rational numbers, and their reduced fractions, with numerators of 81 to 83 digits for the women and of 194 to 198 digits for the men, are in the files \texttt{checks/out\_women.txt} and \texttt{checks/out\_men\_stored.txt}.

\section{Reduction modulo a prime}\label{sec:S4}

In this section and in the part of Section \ref{sec:S5} on semiorders the data are given by distinct types with multiplicities, and \(u(m)\) is the integer of (2.2) of the paper; by Theorem 3.1 of the paper, \(u(m)=[z^m]\Phi(z)\) with one variable per type. For a type \(e=(l,h)\) let \(K(e)\in\{0,1\}^c\) be the indicator vector of the cells \(l+1,\dots,h\) and \(\phi(e)\in\{0,1\}^{c-1}\) that of the boundaries \(l+1,\dots,h-1\). Then \(Z_{K_k}=\sum_eK(e)_kz_e\) and \(Z_{F_j}=\sum_e\phi(e)_jz_e\).

\begin{lemma}\label{lem:frob}
Let $p$ be a prime and let every multiplicity satisfy $m_e<p$. Then
\[
u(m)\equiv[z^m]\ \prod_{j=1}^{c-1}\bigl(1-Z_{F_j}\bigr)\prod_{k=1}^{c}\bigl(1-Z_{K_k}\bigr)^{p-1}\pmod p .
\]
\end{lemma}

\begin{proof}
Over the field $\mathbb F_p$, $(1-Z_{K_k})^p=1-\sum_eK(e)_kz_e^p$, because the coefficients $K(e)_k$ are $0$ or $1$. Hence $1/(1-Z_{K_k})=(1-Z_{K_k})^{p-1}\big/\bigl(1-\sum_eK(e)_kz_e^p\bigr)$, and the last denominator contributes $1$ plus monomials in which some exponent is at least $p$. Such monomials cannot contribute to the coefficient of $z^m$ when all $m_e<p$.
\end{proof}

A type \((l,h)\) may be regarded as an edge joining the nodes \(l\) and \(h\) of the node set \(\{0,1,\dots,c\}\).

\begin{lemma}\label{lem:tree}
Let $e_1,\dots,e_c$ be types whose edges form a spanning tree of $\{0,\dots,c\}$. Then the $c\times c$ matrix $C$ with rows $K(e_1),\dots,K(e_c)$ has determinant $\pm1$.
\end{lemma}

\begin{proof}
Let $H_x$ be the indicator vector of $\{1,\dots,x\}$, so that $K(l,h)=H_h-H_l$ and $H_0=0$. The vectors $H_1,\dots,H_c$ are the rows of a triangular matrix with unit diagonal. Hence $\det C=\det D$, where row $i$ of $D$ has $+1$ in column $h$ and $-1$ in column $l$ for $e_i=(l,h)$, the column of node $0$ being omitted. A tree with at least two nodes has two leaves, hence a leaf $x\ne0$; column $x$ of $D$ has a single non-zero entry $\pm1$, in the row of the edge at $x$. Expanding along this column removes the leaf and its edge and leaves the matrix of a spanning tree of the other nodes, and the claim follows by induction on $c$.
\end{proof}

\begin{theorem}[localisation]\label{thm:local}
Let $T=\{e_1,\dots,e_c\}$ be types whose edges form a spanning tree, with matrix $C$ as in Lemma \ref{lem:tree}, and let $\phi_T$ be the $c\times(c-1)$ matrix with rows $\phi(e_1),\dots,\phi(e_c)$. Let $R$ be a finite set of further types, distinct from one another and from the types of $T$, and for $r\in R$ put
\[
\mu_r=K(r)\,C^{-1},\qquad \mu_0=(1,\dots,1)\,C^{-1},\qquad \psi_r=\phi(r)-\mu_r\phi_T,\qquad \pi=(1,\dots,1)-\mu_0\phi_T ,
\]
integer vectors of lengths $c$, $c$, $c-1$ and $c-1$. Let $\kappa\in\mathbb N^{c}$ and $\nu\in\mathbb N^{R}$, write $|\kappa|=\sum_s\kappa_s$, and let $p$ be a prime with $p>c+|\kappa|$ and $p>\nu_r$ for all $r$. Give type $e_s$ the multiplicity $p-1-\kappa_s$ and type $r$ the multiplicity $\nu_r$. Then
\[
u(m)\equiv[x^{\nu}]\ \Psi(x)\pmod p,\qquad
\Psi(x)=\prod_{s=1}^{c}\Bigl(\mu_{0,s}-\sum_{r\in R}\mu_{r,s}x_r\Bigr)^{\kappa_s}\ \prod_{j=1}^{c-1}\Bigl(\pi_j-\sum_{r\in R}\psi_{r,j}x_r\Bigr).
\]
The polynomial $\Psi$ has integer coefficients and does not depend on $p$.
\end{theorem}

\begin{proof}
Write $y_s$ for the variable of $e_s$ and $x_r$ for that of $r$, and let $N_p(x,y)$ be the polynomial of Lemma \ref{lem:frob}; its total degree is at most $c(p-1)+c-1$. All multiplicities are below $p$, so $u(m)\equiv[x^{\nu}y^{m_T}]N_p$ with $m_T=(p-1-\kappa_s)_s$. Computations from here on are in $\mathbb F_p$.

\emph{Step 1, a coefficient as a sum.} For an integer $a\ge0$, $\sum_{t\in\mathbb F_p}t^a$ equals $-1$ if $a$ is a positive multiple of $p-1$ and $0$ otherwise. Hence for a polynomial $g(y)=\sum_\eta g_\eta y^\eta$,
\[
\sum_{y\in\mathbb F_p^c}y^{\kappa}g(y)=(-1)^c\sum g_\eta ,
\]
the sum on the right over the exponents $\eta$ for which every $\eta_s+\kappa_s$ is a positive multiple of $p-1$. Since $0\le\kappa_s\le p-1$, the smallest such exponent is $\eta=m_T$, of total degree $c(p-1)-|\kappa|$, and every other one has total degree at least $c(p-1)-|\kappa|+(p-1)$. Apply this to $g_{\nu'}(y)=[x^{\nu'}]N_p$, of total degree at most $c(p-1)+c-1-|\nu'|$. Because $p-1>c-1+|\kappa|$, no exponent other than $m_T$ occurs, and $m_T$ itself can occur only if $|\nu'|\le c-1+|\kappa|$. With $G(x)=\sum_{y\in\mathbb F_p^c}y^{\kappa}N_p(x,y)$ this says
\begin{equation}
[x^{\nu'}y^{m_T}]N_p=(-1)^c[x^{\nu'}]G(x)\ \text{ for all }\nu',\qquad \deg G\le c-1+|\kappa|<p-1. \label{eq:G}
\end{equation}

\emph{Step 2, the sum in closed form.} Fix $a\in\mathbb F_p^R$ and substitute $x=a$. The values $\zeta_k=Z_{K_k}(a,y)=\sum_sC_{sk}y_s+\sum_rK(r)_ka_r$ are the coordinates of $\zeta=yC+\sum_ra_rK(r)$, and $y\mapsto\zeta$ is a bijection of $\mathbb F_p^c$ because $\det C=\pm1$. In terms of $\zeta$,
\[
y=\Bigl(\zeta-\sum_ra_rK(r)\Bigr)C^{-1},\qquad
\bigl(Z_{F_j}\bigr)_{j}=y\,\phi_T+\sum_ra_r\phi(r)=\zeta\,C^{-1}\phi_T+\sum_ra_r\psi_r ,
\]
and $(1-\zeta_k)^{p-1}$ is $1$ if $\zeta_k\ne1$ and $0$ if $\zeta_k=1$. Therefore $G(a)=\sum_{\zeta}\prod_k[\zeta_k\ne1]\;h_a(\zeta)$, where
\[
h_a(\zeta)=\prod_{s=1}^{c}y_s^{\kappa_s}\ \prod_{j=1}^{c-1}\Bigl(1-\bigl(\zeta C^{-1}\phi_T\bigr)_j-\sum_ra_r\psi_{r,j}\Bigr)
\]
is a polynomial in $\zeta$ of total degree at most $|\kappa|+c-1<p-1$. Write
\[
\prod_{k=1}^{c}[\zeta_k\ne1]=\sum_{A\subseteq\{1,\dots,c\}}(-1)^{|A|}\prod_{k\in A}[\zeta_k=1].
\]
For $A\ne\{1,\dots,c\}$ the sum of $h_a$ over the $\zeta$ with $\zeta_k=1$ for $k\in A$ runs freely over at least one coordinate, in which every monomial has degree below $p-1$, and so vanishes. Only $A=\{1,\dots,c\}$ remains: $G(a)=(-1)^ch_a(1,\dots,1)$. At $\zeta=(1,\dots,1)$, $y_s=\mu_{0,s}-\sum_ra_r\mu_{r,s}$ and the $j$th factor is $\pi_j-\sum_ra_r\psi_{r,j}$, so $G(a)=(-1)^c\Psi(a)$ for every $a\in\mathbb F_p^R$.

\emph{Step 3.} $G$ and $(-1)^c\Psi$ are polynomials over $\mathbb F_p$ of total degree below $p-1$ that agree at every point of $\mathbb F_p^R$; a polynomial of degree below $p$ in each variable that vanishes on $\mathbb F_p^R$ is zero, so they are equal. With \eqref{eq:G} for $\nu'=\nu$, $u(m)\equiv(-1)^c[x^\nu]G=[x^\nu]\Psi$. Since $C^{-1}$ is integral, so are the vectors $\mu_r,\mu_0,\psi_r,\pi$.
\end{proof}

Thus the multiplicity \(p-1-\kappa\) acts, modulo \(p\), as a multiplicity \(-1-\kappa\). Lemma \ref{lem:tree} held for 1060 of 1060 random spanning trees with \(c\le8\). On 211 of 211 random cases Lemma \ref{lem:frob} held, and Theorem \ref{thm:local} agreed with direct counts on 300 of 300 random spanning trees and row sets with \(c\le4\) and \(p\in\{5,7\}\) (90 with a non-zero residue). The condition \(p>c+|\kappa|\) cannot be dropped, since among 201 random cases violating it the congruence failed in 13. Whether it is sharp was not examined.

\begin{corollary}[saturated congruence]\label{cor:sat}
Let the family consist of $p-1$ elements of each of $c$ types whose edges form a spanning tree and of one element of each of $c-1$ further types $r_1,\dots,r_{c-1}$, and let $\Sigma$ be the $(c-1)\times(c-1)$ integer matrix with rows $\psi_{r_1},\dots,\psi_{r_{c-1}}$. Then for every prime $p>c$ the order $P$, which has $cp-1$ elements, satisfies
\[
e(P)\equiv-\operatorname{per}(\Sigma)\pmod p .
\]
\end{corollary}

\begin{proof}
Take $\kappa=0$ and $\nu=(1,\dots,1)$ in Theorem \ref{thm:local}. The coefficient of $x_{r_1}\cdots x_{r_{c-1}}$ in $\prod_j(\pi_j-\sum_r\psi_{r,j}x_r)$ is $(-1)^{c-1}\operatorname{per}(\Sigma)$, and by (2.2) of the paper and Wilson's theorem $e(P)=u(m)\,((p-1)!)^c\equiv(-1)^cu(m)$.
\end{proof}

Modulo all primes \(p>c\) the residues of these counts are therefore those of a single integer, the permanent of an integer matrix read off from the types. This corollary agreed with direct counts on 200 of 200 random cases (\(c\le4\), \(p\le7\); \(\operatorname{per}(\Sigma)\) took the values \(-2,-1,0,1\) and was non-zero in 138).

\section{Complexity}\label{sec:S5}

First, a remark is made on the data \(P_t\) of Theorem 7.1 of the paper, built from a matrix with rows \(a_i,\dots,b_i\), \(i=1,\dots,d\), and \(v\) columns.

\begin{remark}\label{rem:distinct}
Ties are not needed. Replace the $t$ tied observations of column $j$ by exact observations at $j-(t-\rho)/(4t)$, $\rho=1,\dots,t$, and the region of row $i$ by $(a_i-\tfrac12+\delta_i,\ b_i+\delta_i]$ with $\delta_i=i/(4(d+1))$. All endpoints are then distinct. No relation between a row and an exact observation or between two rows changes, since $0<\delta_i<\tfrac14$, and the tied observations of a column become a chain, which divides the count by $t!$ for each column. So the new data have exactly $Q(t+1)$ consistent orderings. If $A$ is monotone, both endpoints of the row regions increase with $i$, so that no row region contains another.
\end{remark}

For 250 random matrices with consecutive ones (\(d\le4\), \(v\le5\)) formula (c) returned \(\operatorname{inj}(A)\) in every case, for the tied data and for the data of Remark \ref{rem:distinct}, and in the 153 monotone cases no row region contained another. Theorems 3.4 and 7.1 of the paper together say that counting the consistent orderings of interval-censored data and computing the permanent of \(0/1\) matrices with consecutive ones are polynomial-time equivalent.

\subsection*{Semiorders}\label{semiorders}
\addcontentsline{toc}{subsection}{Semiorders}

This subsection proves Theorem 7.2 of the paper, restated below as Theorem \ref{thm:semi}.

An interval order is a \emph{semiorder} when it has no elements \(a\prec b\prec c\) together with a fourth element unrelated to all three. By the theorem of Scott and Suppes \citeyearpar{ScottSuppes1958} the semiorders are the orders of regions of equal length. Theorem \ref{thm:semi} produces its semiorders as families of non-nesting integer regions and does not construct such a representation. The construction of Theorem 7.1 of the paper is not a semiorder, since its row regions contain many exact observations. A different mechanism, Theorem \ref{thm:local}, takes its place.

Call a family of types \emph{non-nesting} when no two of its types satisfy \(l<l'\) and \(h'<h\).

\begin{lemma}\label{lem:nonnest}
The order (2.1) of the paper of a non-nesting family, with any multiplicities, is a semiorder.
\end{lemma}

\begin{proof}
It is an interval order. If $a\prec b\prec c$ and $x$ is unrelated to $a$ and to $c$, then $l_x<h_a\le l_b$ and $h_b\le l_c<h_x$, so the type of $b$ is nested in that of $x$.
\end{proof}

A direct search found no such four elements in 952 of 952 random non-nesting families of four to nine elements.

\emph{The zigzag design.} Let \(c+1=2w\) with \(w\ge2\), and let the nodes \(0,\dots,c\) be labelled L or H, \(w\) of each, the L-nodes being \(\ell_1<\dots<\ell_w\) and the H-nodes \(\eta_1<\dots<\eta_w\), such that
\[
\ell_i<\eta_i\ \ (i=1,\dots,w),\qquad \ell_1=0,\quad\eta_1=1,\quad\ell_w=c-1,\quad\eta_w=c .
\]
The \emph{tree types}, numbered \(s=1,\dots,c\), are \(e_{2i-1}=(\ell_i,\eta_i)\) for \(i=1,\dots,w\) and \(e_{2i}=(\ell_i,\eta_{i+1})\) for \(i=1,\dots,w-1\). Their edges form the path \(\eta_1,\ell_1,\eta_2,\ell_2,\dots,\eta_w,\ell_w\) through all nodes. The \emph{row types} are indexed by the nodes \(1,\dots,c-1\):

\begin{itemize}
\tightlist
\item
  for an L-node \(\ell_j\), \(j\ge2\): the type \((\ell_i,\ell_j)\), where \(i\) is the number of H-nodes below \(\ell_j\), with the interval \(I=[2i,2j-1]\) of path positions;
\item
  for an H-node \(\eta_j\), \(j\le w-1\): the type \((\eta_j,\eta_{i+1})\), where \(i\) is the number of L-nodes below \(\eta_j\), with the interval \(I=[2j-1,2i]\).
\end{itemize}

In the first case \(1\le i\le j-1\), because \(\eta_1=1<\ell_j<\eta_j\); in the second \(j\le i\le w-1\), because \(\ell_j<\eta_j<\ell_w\). So both are types, and the intervals are non-empty. Let \(\varepsilon_s=-1\) for odd \(s\) and \(+1\) for even \(s\), and \(\delta_s=1\) except \(\delta_1=\delta_c=0\).

\begin{lemma}[zigzag design]\label{lem:zigzag}
(a) The $2c-1$ tree and row types are distinct and non-nesting.

(b) In the notation of Theorem \ref{thm:local}, with $T$ the tree types and $R$ the row types: $\psi_r$ is minus the unit vector of the node of $r$, $\pi=0$, $\mu_{r,s}=\varepsilon_s$ for $s\in I_r$ and $0$ otherwise, and $\mu_{0,s}=\varepsilon_s\delta_s$. Consequently
\[
\Psi(x)=\prod_{r\in R}x_r\ \prod_{s=1}^{c}\varepsilon_s^{\kappa_s}\Bigl(\delta_s-\sum_{r:\,s\in I_r}x_r\Bigr)^{\kappa_s}.
\]

(c) Let $\mathcal Q$ be a set of $q$ row types and $J$ a set of $q$ path positions, and let $B$ be the $q\times q$ matrix with $B_{r,s}=1$ if $s\in I_r$ and $0$ otherwise, $r\in\mathcal Q$, $s\in J$. With $\kappa$ the indicator of $J$ and $\nu_r=2$ for $r\in\mathcal Q$, $\nu_r=1$ otherwise,
\[
[x^{\nu}]\Psi=(-1)^q\prod_{s\in J}\varepsilon_s\cdot\operatorname{per}(B).
\]
\end{lemma}

\begin{proof}
(a) Along the path the tree types increase weakly in both coordinates: $(\ell_i,\eta_i)$, $(\ell_i,\eta_{i+1})$, $(\ell_{i+1},\eta_{i+1})$. The row type $(\ell_i,\ell_j)$ has $\eta_i<\ell_j<\eta_{i+1}$ and lies between $e_{2i-1}$ and $e_{2i}$, with the same first coordinate; the row type $(\eta_j,\eta_{i+1})$ has $\ell_i<\eta_j<\ell_{i+1}$ and lies between $e_{2i}$ and $e_{2i+1}$, with the same second coordinate. So all types form a chain in the componentwise order, which excludes nesting, and they are distinct because the row types have an L-node as upper end or an H-node as lower end.

(b) Since the tree types form a spanning path, Lemma \ref{lem:tree} applies. Write $\mathbf 1(u,v]$ for the indicator vector of $\{u+1,\dots,v\}$. From $K(l,h)=\mathbf 1(l,h]$ and $\phi(l,h)=\mathbf 1(l,h-1]$,
\begin{align*}
K(e_{2i})-K(e_{2i+1})&=\mathbf 1(\ell_i,\ell_{i+1}], & \phi(e_{2i})-\phi(e_{2i+1})&=\mathbf 1(\ell_i,\ell_{i+1}],\\
K(e_{2i})-K(e_{2i-1})&=\mathbf 1(\eta_i,\eta_{i+1}], & \phi(e_{2i})-\phi(e_{2i-1})&=\mathbf 1(\eta_i-1,\eta_{i+1}-1].
\end{align*}
For the row $r=(\ell_i,\ell_j)$, summing the first line over $i,\dots,j-1$ gives $K(r)=\sum_{s\in I_r}\varepsilon_sK(e_s)$, which is the claim on $\mu_r$, and $\psi_r=\phi(r)-\mathbf 1(\ell_i,\ell_j]=\mathbf 1(\ell_i,\ell_j-1]-\mathbf 1(\ell_i,\ell_j]$, minus the unit vector of $\ell_j$. For the row $r=(\eta_j,\eta_{i+1})$, summing the second line over $j,\dots,i$ gives $K(r)=\sum_{s\in I_r}\varepsilon_sK(e_s)$ and $\psi_r=\mathbf 1(\eta_j,\eta_{i+1}-1]-\mathbf 1(\eta_j-1,\eta_{i+1}-1]$, minus the unit vector of $\eta_j$. Finally $(1,\dots,1)=\mathbf 1(\ell_1,\ell_w]+K(e_c)$, and the first line summed over $1,\dots,w-1$ gives $\mu_{0,s}=\varepsilon_s$ for $2\le s\le c-1$, $\mu_{0,1}=0$ and $\mu_{0,c}=-1+1=0$; the same sum for $\phi$ gives $\mu_0\phi_T=\mathbf 1(0,c-1]+\phi(e_c)=(1,\dots,1)$, as $\phi(e_c)=\phi(c-1,c)=0$, so $\pi=0$. Every node $1,\dots,c-1$ carries exactly one row, so $\prod_j(\pi_j-\sum_r\psi_{r,j}x_r)=\prod_rx_r$.

(c) By (b), $[x^\nu]\Psi$ is the coefficient of $\prod_{r\in\mathcal Q}x_r$ in $\prod_{s\in J}\varepsilon_s(\delta_s-\sum_{r:\,s\in I_r}x_r)$, which is $(-1)^q\prod_{s\in J}\varepsilon_s$ times the number of bijections from $J$ to $\mathcal Q$ that send every $s$ to a row with $s\in I_r$.
\end{proof}

Only the rows of H-nodes and the even path positions are needed below. The row of \(\eta_j\) contains the even position \(2q\) exactly when \(j\le q\le g_j\), where \(g_j\) is the number of L-nodes below \(\eta_j\).

\begin{lemma}[embedding]\label{lem:embed}
Let $A$ be a monotone $d\times d$ matrix, row $i$ having its ones in the columns $\alpha_i,\dots,\beta_i$, with $\alpha_i\le\beta_i$ and both sequences non-decreasing. Put $\sigma_q=q(d+1)+1$, $w=\sigma_d+2$, $j_i=\sigma_{\alpha_i}-(d-i)$, and
\[
g_j=\max\bigl(\{j\}\cup\{\sigma_{\beta_i}:\ j_i\le j\}\bigr),\qquad j=1,\dots,w .
\]
Then the word $\mathrm L^{g_1}\mathrm H\,\mathrm L^{g_2-g_1}\mathrm H\cdots\mathrm L^{g_w-g_{w-1}}\mathrm H$ is a labelling as required for the zigzag design, with $c=2d^2+2d+5$, in which $g_j$ is the number of L-nodes below $\eta_j$; and with $\mathcal Q$ the rows of $\eta_{j_1},\dots,\eta_{j_d}$ and $J=\{2\sigma_1,\dots,2\sigma_d\}$, the matrix $B$ of Lemma \ref{lem:zigzag}(c) is $A$.
\end{lemma}

\begin{proof}
The $j_i$ increase strictly, since $j_{i+1}-j_i=\sigma_{\alpha_{i+1}}-\sigma_{\alpha_i}+1\ge1$, and $\sigma_{\alpha_i-1}<j_i\le\sigma_{\alpha_i}$ because $0\le d-i<d+1$. Also, the sequence $g$ is non-decreasing with $g_j\ge j$. As $j_1\ge\sigma_1-(d-1)=3$, $g_1=1$; as all $\sigma_{\beta_i}\le\sigma_d=w-2$, $g_{w-1}=w-1$ and $g_w=w$. So the word has $w$ letters of each kind, the $j$th H is preceded by $g_j\ge j$ letters L (hence $\ell_j<\eta_j$), it begins with LH and ends with LH; this is the required labelling, with $c+1=2w=2d(d+1)+6$. Since $\beta$ is non-decreasing and $\sigma_{\beta_i}\ge\sigma_{\alpha_i}\ge j_i$, $g_{j_i}=\sigma_{\beta_i}$. Also $j_i\le w-2$, so the rows of $\eta_{j_i}$ exist. The row of $\eta_{j_i}$ contains position $2\sigma_q$ exactly when $j_i\le\sigma_q\le\sigma_{\beta_i}$, that is when $\alpha_i\le q\le\beta_i$.
\end{proof}

\begin{theorem}[monotone permanents from semiorders]\label{thm:semi}
Let $A$ be a monotone $d\times d$ matrix without zero rows, $c=2d^2+2d+5$, and $p$ a prime with $p>c+d$. In the zigzag design of Lemma \ref{lem:embed} give the tree types at the positions of $J$ the multiplicity $p-2$, the other tree types $p-1$, the row types of $\mathcal Q$ the multiplicity $2$ and the other row types $1$. The resulting order $P_p$ is a semiorder with $pc-1$ elements, and
\[
\operatorname{per}(A)\equiv(-1)^d\,e(P_p)\,\Bigl(\prod_em_e!\Bigr)^{-1}\pmod p ,
\]
the inverse being taken modulo $p$. Consequently $\operatorname{per}(A)$ is computed in polynomial time from the numbers of linear extensions of $d$ semiorders $P_p$, with $p$ ranging over the $d$ smallest primes above $c+d$; these primes are below $(c+d)^3$, and each semiorder has $O(d^8)$ elements.
\end{theorem}

\begin{proof}
$P_p$ is a semiorder by Lemmas \ref{lem:zigzag}(a) and \ref{lem:nonnest}; it has $c(p-1)-d+(c-1)+d$ elements. All multiplicities are below $p$, so $\prod_em_e!$ is invertible modulo $p$ and $e(P_p)(\prod_em_e!)^{-1}\equiv u(m)$ by (2.2) of the paper. Theorem \ref{thm:local} applies with $\kappa$ the indicator of $J$, $|\kappa|=d$, and $\nu\le2$, and with Lemmas \ref{lem:zigzag}(c) and \ref{lem:embed} it gives $u(m)\equiv(-1)^d\operatorname{per}(A)$, all positions of $J$ being even.

Let $N=c+d\ge10$. Since $0\le\operatorname{per}(A)\le d!<N^d$, the residues of $\operatorname{per}(A)$ modulo $d$ distinct primes above $N$ determine it by the Chinese remainder theorem. The least common multiple of $1,\dots,x$ is at least $2^x$ for $x\ge7$ \citep{Nair1982} and at most $x^{\pi(x)}$, where $\pi(x)$ is the number of primes up to $x$; hence $\pi(x)\ge x/\log_2x$, and the number of primes in $(N,N^3]$ is at least $N^3/(3\log_2N)-N\ge N\ge d$, because $N^2\ge6\log_2N$ for $N\ge10$. So the $d$ primes can be taken below $N^3=O(d^6)$, each $P_p$ has fewer than $N^3c=O(d^8)$ elements, and the numbers $e(P_p)$ have polynomially many digits.
\end{proof}

Lemma \ref{lem:zigzag} was confirmed by exact linear algebra from the definitions of Theorem \ref{thm:local} for all 23 admissible labellings with \(w\le6\), with part (c) on 122 random choices of \(\mathcal Q\) and \(J\). For all 57 monotone matrices with \(d\le3\), Lemma \ref{lem:embed} and the coefficient \((-1)^d\operatorname{per}(A)\) computed from the definitions were confirmed, and the identity \(B=A\) for 49 random monotone matrices with \(d=4,5\).

Counts of linear extensions were used to test the whole chain in 29 cases. Of these, 15 with \(c=3,5\) used a direct recursion that does not use the site formula, and 12 with \(c=5,7\) and 54 to 90 elements used the algorithm of Section 4 of the paper. The other two were the instances of Theorem \ref{thm:semi} itself for the \(1\times1\) matrix \((1)\) with \(p=11\) and \(p=13\), semiorders of 98 and 116 elements whose counts have 102 and 129 digits. In all cases the residue was the predicted one. All permanents in these cases equal \(1\), and four further cases with \(c=7\), \(p=11\) and \(\operatorname{per}(B)=2\) gave the predicted residues as well. For \(d=2\), where \(c=17\), the recurrence of Section 4 of the paper was run modulo \(p\) itself for \(p=23\) and \(p=29\) (semiorders of 390 and 492 elements). At both primes the residue was \(\operatorname{per}(A)\), namely \(0,1,1,0\), for four of the six monotone \(2\times2\) matrices without zero rows. The other two need about \(6\times10^{10}\) multiply-adds and \(8.1\times10^{9}\) states at \(p=23\), even with the removal of the last class (\texttt{out\_semi\_d2\_plan.txt}), and were not computed. No instance of Theorem \ref{thm:semi} with a permanent above \(1\) has therefore been run.

\section{Numerical tests of the statements proved in the paper}\label{sec:S6}

Tests of the statements proved in this supplement are reported with them. This section reports the tests of the statements whose proofs are in the paper. Counts by enumeration use a recursion over subsets of elements, itself compared with enumeration of all permutations on 300 random families. Random families have ties and twins unless stated otherwise.

\emph{Theorem 3.1 and Corollary 3.2 (site formula and expansion over sites).} The sum of Corollary 3.2, taken over all assignments, agreed with enumeration on 600 of 600 random families (\(n\le6\), \(c\le5\)). The coefficient of Theorem 3.1, extracted from the power series in its form with twins, agreed on 400 of 400 families with up to four types and multiplicities up to four with a direct recursion for \(u(m)\).

\emph{Vandal's partition (Section 3 of the paper).} The factorisation of Theorem 3.1, grouped by the block of every element and the first element of every block, was compared with the partition of \citet{Vandal1998} into marked configurations on 1500 random families (\texttt{check\_vandal.py}). The factorisation of \(P\) refined Vandal's partition of the reflected order in all 1500 and coincided with it in 1145. That of the reflected order refined Vandal's partition of \(P\) in all 1500 and coincided with it in 1335. Without reflection, the factorisation of \(P\) refined Vandal's partition of \(P\) in only 716 of the 1500. For the regions \((1,2]\), \((0,3]\) and \((1,3]\), with \(e(P)=6\), Vandal's partition has three classes, and the factorisation has four in the first pairing and five in the second, while without reflection the refinement fails.

\emph{Theorem 3.3 (reciprocity).} Parts (c) and (d) agreed with enumeration on 600 of 600 random families, and (a) on 200 of 200. For (b), the polynomial of degree at most \(n\) through the values \(S(0),\dots,S(n)\) returned \(S(n+1)\) and \(S(n+2)\) on 300 of 300 families.

\emph{Theorem 3.4 (counts from permanents).} On 150 of 150 random families (\(n\le4\), \(c\le3\), padded matrices of up to 14 rows) the permanents, divided by the factorials and combined as in the theorem, returned the count obtained by enumeration.

\emph{Proposition 4.1 (Gamma-gap form).} Reported with Proposition \ref{prop:unitpass} above: 1496 of 1496 by summation term by term.

\emph{Equation (2.4) (fiducial expectations).} The identity is proved in Section 2.2 of the paper. It was checked exactly on 400 random small data sets with exact observations and ties (\(n\le6\), \texttt{check\_fid.py}). Given a consistent ordering, the coordinates of \(U^\ast\) are uniform order statistics, so \(\mathbb{E}F^U(t)\) and \(\mathbb{E}F^L(t)\) are averages of positions divided by \(n+1\) over the consistent orderings. Computed in this way, without the counts \(LC(t)\) and \(RC(t)\), both expectations agreed with (2.4) in every case.

\emph{Theorem 6.1 (parity).} The theorem agreed with enumeration on 3000 of 3000 random families with ties (\(n\le9\), \(c\le9\); 611 odd counts) and on 2000 of 2000 with distinct endpoints (491 odd counts).

\emph{Theorem 7.1.} Reported with Remark \ref{rem:distinct} above.

\emph{Lemma 5.2, Theorem 5.1 and Corollary 5.3 (random intervals).} The limit statements cannot be tested on small cases, and the following finite checks were made instead. The value \(\Lambda_\nu(\mu^\ast)=-2\log2\) agreed with numerical quadrature to 20 digits, and \(g(t)=1\) at \(t=0.05,0.2,0.5,0.77,0.95\) to the working precision of 25 digits, as did \(\int_0^1w^{-1}\log\{(1+w)/(1-w)\}\,\mathrm dw=\pi^2/4\). Exact counts \(e_n\) for samples of \(n\) intervals with independent uniform endpoints were computed by the recurrence of Proposition \ref{prop:unitpass} after deleting the gaps of shape \(0\), with Chinese remaindering. On 200 samples with \(n\le11\) the result equalled the count by enumeration. Table \ref{tab:random} gives \(n^{-1}\log(e_n/n!)\) and the bound of Lemma 5.2 with \(a^\ast(x)=\sin^2(\pi x/2)\). In each of the 194 samples the bound lay below the exact value. Samples whose sweep needed more than \(1.5\times10^{9}\) multiply-adds were not counted. This rule excluded none of the samples drawn for \(n\le60\), one of 9 for \(n=70\) and 14 of 18 for \(n=80\). The last two rows, and the last in particular, are therefore biased towards samples with little overlap. At these sample sizes the values are far from the limit \(\log\frac14=-1.3863\), and no statement about the rate of convergence is made.

\begin{table}[ht]
\centering
\caption{Exact counts for random intervals with uniform endpoints: mean, smallest and largest value of $n^{-1}\log(e_n/n!)$ over the samples, and mean of the lower bound $n^{-1}\sum_i\log\{a^\ast(R_i)-a^\ast(L_i)\}$.}\label{tab:random}
\begin{tabular}{rrrrrr}
\toprule
$n$ & samples & mean & smallest & largest & mean of bound\\
\midrule
10 & 40 & $-0.4506$ & $-0.8634$ & $0.0000$ & $-1.3833$\\
20 & 40 & $-0.6425$ & $-1.0667$ & $-0.2503$ & $-1.3802$\\
30 & 40 & $-0.7309$ & $-1.1552$ & $-0.4877$ & $-1.3576$\\
40 & 30 & $-0.7824$ & $-0.9974$ & $-0.5528$ & $-1.3440$\\
50 & 20 & $-0.8474$ & $-1.0461$ & $-0.6471$ & $-1.3735$\\
60 & 12 & $-0.9310$ & $-1.0773$ & $-0.7708$ & $-1.4796$\\
70 & 8 & $-0.9462$ & $-1.1463$ & $-0.6836$ & $-1.4394$\\
80 & 4 & $-0.9063$ & $-1.0232$ & $-0.8254$ & $-1.3780$\\
\bottomrule
\end{tabular}
\end{table}

On 200 further samples with \(n\le9\) for each of the grids \((m,M)=(4,4)\) and \((3,8)\), the union bound (5.1) of the paper held against the exact count in every case. Table \ref{tab:gap} compares the exact exponent with the maximised log-likelihood \(J_n\) per observation, on further samples of sizes \(n=10,20,30,40,50\) (40, 40, 30, 20 and 12 samples). Here \(J_n\) was computed by the algorithm of \citet{Turnbull1976} on the innermost intervals. This algorithm increases the likelihood at every step, so the value used is a lower bound for \(J_n\) and the gaps shown are upper bounds for the true gaps. All gaps lie in the window \([0,\log n-n^{-1}\log n!]\) left by the bounds of \citet{KahnKim1995}, and their means decrease slowly, as Theorem 5.1 requires them to tend to \(0\) (\texttt{check\_random2.py}).

\begin{table}[ht]
\centering
\caption{Gap $n^{-1}\log(e_n/n!)-J_n$ between the exact exponent and the maximised log-likelihood per observation, for random intervals with uniform endpoints.}\label{tab:gap}
\begin{tabular}{rrrrrrr}
\toprule
$n$ & samples & mean gap & smallest & largest & window & mean $J_n$\\
\midrule
10 & 40 & $0.2543$ & $0.0981$ & $0.4530$ & $0.7921$ & $-0.7668$\\
20 & 40 & $0.2392$ & $0.1362$ & $0.3263$ & $0.8790$ & $-0.8794$\\
30 & 30 & $0.2339$ & $0.1560$ & $0.3236$ & $0.9126$ & $-1.0126$\\
40 & 20 & $0.2224$ & $0.1547$ & $0.2663$ & $0.9309$ & $-1.0280$\\
50 & 12 & $0.2171$ & $0.1769$ & $0.2437$ & $0.9425$ & $-1.0828$\\
\bottomrule
\end{tabular}
\end{table}

\section{Programs and files}\label{sec:files}

The folder \texttt{checks} contains the following.

\begin{enumerate}
\def\labelenumi{\arabic{enumi}.}
\tightlist
\item
  Library files are \texttt{core.py} (enumeration), \texttt{onesided.py} (the recursion of Proposition 2.1(b)), \texttt{gammagap.py} (the Gamma-gap form and the recurrence, with and without the removal of the last class), \texttt{arith.py} (polynomial arithmetic for Section \ref{sec:S4}), \texttt{semi.py} (the zigzag design), \texttt{datatypes.py} (data to types) and \texttt{exact.py} (Chinese remaindering).
\item
  \texttt{unitpass.c}: the compiled recurrence modulo a prime below \(2^{31}\).
\item
  Each test is a file whose name begins with \texttt{check\_}, and its output is in the file whose name begins with \texttt{out\_} and has the same ending. These endings are \texttt{solved}, \texttt{site}, \texttt{algorithm}, \texttt{unitpass\_c}, \texttt{arith}, \texttt{lemmas}, \texttt{complexity}, \texttt{endtoend}, \texttt{semi\_d2}, \texttt{random}, \texttt{random2}, \texttt{constant} and \texttt{fid}. The file \texttt{unitpass} is the compiled form of \texttt{unitpass.c}. Sizes of the sweeps for the two data sets are in \texttt{out\_profile.txt}, and the bounds used for the Chinese remainder theorem in \texttt{out\_bound\_women.txt} and \texttt{out\_bound\_men.txt}.
\item
  \texttt{data}: the two groups of the diabetic nephropathy data. \texttt{run\_women.py}, \texttt{out\_women.txt}: the count and the eight fractions for the women. \texttt{bound\_men.py}, \texttt{out\_men\_stored.txt}: the bound and the recombination, by \texttt{men\_times/crt\_times.py}, of the residues of the two programs for the men at 27 primes, with the eight fractions. \texttt{stored}: the residues, fractions and validation log of the first implementation for another set of times, used by the tests in \texttt{men\_second}.
\item
  \texttt{check\_vandal.py} and \texttt{out\_vandal.txt} compare the factorisation of Theorem 3.1 of the paper with Vandal's partition, and \texttt{semi\_d2\_plan.py} and \texttt{out\_semi\_d2\_plan.txt} give the sizes of the two \(2\times2\) instances of Theorem \ref{thm:semi} that were not computed.
\item
  \texttt{men\_second}: the second, independently written program \texttt{gsweep.c} for the men, with its plan, report, logs, tests, and residues (\texttt{results.txt}, which include those of \(C\) and those of the further counts for another set of four times), and \texttt{crt\_second.py} with its output, which rebuilds \(C\) from the residues of this program alone.
\item
  \texttt{men\_times}: the problem files, the scripts that ran the second program, the residues of the first implementation (\texttt{gpu\_men.txt}) and of the second (\texttt{results.txt}) for the times of Table 1, the logs, \texttt{timings.txt}, \texttt{crt\_times.py} with its output \texttt{out\_men\_stored.txt}, and \texttt{women\_check\_times.py} with its output.
\end{enumerate}

\bibliography{interval_order_counting.bib}